\documentclass[preprint,12pt]{elsarticle}

\usepackage{amssymb}
\usepackage{amsmath}
\usepackage{xurl} 

\journal{Mathematics and Computers in Simulation}

\begin{document}

\begin{frontmatter}



\title{Physics-informed neural networks with fourth-order locally linearized Runge--Kutta integration for parameter estimation in nonlinear dynamical systems}


\renewcommand{\theaffn}{\arabic{affn}}
\author[ism,sokendai]{Fumikazu Miwakeichi\corref{cor1}}
\ead{miwake1@ism.ac.jp}
\cortext[cor1]{Corresponding author.}
\author[ism,sokendai]{Keisuke Yano}
\author[ism,sokendai,riken,riken-cbs]{Akifumi Okuno}

\affiliation[ism]{organization={The Institute of Statistical Mathematics},
                  addressline={10-3 Midori-cho}, city={Tachikawa},
                  state={Tokyo}, postcode={190-8562}, country={Japan}}
\affiliation[sokendai]{organization={Statistical Science Program, Graduate Institute for Advanced Studies, The Graduate University for Advanced Studies, SOKENDAI},
                       addressline={10-3 Midori-cho}, city={Tachikawa},
                       state={Tokyo}, postcode={190-8562}, country={Japan}}
\affiliation[riken]{organization={RIKEN Center for Advanced Intelligence Project},
                    addressline={1-4-1 Nihonbashi, Chuo-ku}, city={Tokyo},
                    postcode={103-0027}, country={Japan}}
\affiliation[riken-cbs]{organization={RIKEN Center for Brain Science},
                        addressline={2-1 Hirosawa}, city={Wako},
                        state={Saitama}, postcode={351-0198}, country={Japan}}

\begin{abstract}
Standard physics-informed neural networks (PINNs) evaluate a differential residual at each collocation point by comparing the time derivative of the network output with the vector field of the model.
With sparse, noisy observations, parameter estimates can be inaccurate even when these residuals are small.
We tested whether constraining the change in state over a finite interval improves parameter estimation.
Using the current parameter estimates, we integrated the governing equations one step from the network prediction at the start of the interval and compared the result with its prediction at the end.
Because integration error enters this constraint, we examined fourth-order locally linearized Runge--Kutta integration (LLRK4), originally developed for solving ordinary differential equations.
LLRK4 advances the local affine dynamics with a matrix exponential and corrects the nonlinear remainder with the classical fourth-order Runge--Kutta method (RK4).
We compared standard PINNs and variants using RK4, local linearization, or LLRK4 using a cubic decay model, the Van der Pol oscillator, and the Lorenz system, with one observed state variable per model.
We counted a trial as successful when every parameter estimate was within 5\% of its true value.
With one step per collocation interval, the LLRK4 variant had the most sampling conditions with a success rate of at least 50\% in seven of the nine combinations of model and noise level.
When we varied the step size at fixed observation and collocation intervals, the most effective step size depended on the model and sampling conditions.
\end{abstract}


\end{frontmatter}



\section{Introduction}
\label{sec:introduction}

Mathematical models based on differential equations are used to understand how physical systems evolve and to predict their future behavior. Applying such a model to a physical system often requires estimating unknown parameters from observations. For an oscillator, for example, a time series of position measurements can be used to estimate parameters governing the restoring force and damping.

{\rightskip=0pt plus 3em\relax In nonlinear dynamical systems, parameter estimation depends on whether the available observations can distinguish trajectories generated by different parameter values. When sampling is coarse, two trajectories may differ substantially between observations yet take similar values at the observation times. These differences can be harder to detect when only some state variables are observed and the measurements are noisy. Even under these conditions, the governing equations provide information about how the state can evolve between observations. Established approaches that combine observations with the governing equations include prediction-error and likelihood-based methods \cite{Ljung2002}, generalized smoothing \cite{Ramsay2007}, and filtering methods \cite{JimenezOzaki2006,Jimenez2021}.\par}

Physics-informed neural networks (PINNs), introduced by Raissi et al.\ \cite{Raissi2019}, offer another way to combine these two sources of information. In a continuous-time PINN, a neural network takes time as its input and represents the state trajectory. Its predictions are compared with measurements at the observation times. At collocation points, which can be placed independently of those times, the time derivative of the predicted trajectory is compared with the derivative prescribed by the governing equations. The equations can thus inform the joint estimation of the trajectory and unknown parameters even at times when no measurements are available. This framework has also been applied to inverse problems in which time-series observations are available for only a subset of the state variables \cite{Yazdani2020}.

Small differential residuals at the collocation points, however, do not ensure that the predicted trajectory follows the governing equations between those points. With sparse observations, a trajectory obtained with inaccurate parameter values may fit the data well and still have small residuals at every collocation point. Adding collocation points enforces the equations at more times, but increases the computational cost without adding observations. Approaches to improving PINN training include balancing the gradients of the loss terms \cite{Wang2021} and adapting the placement of collocation points to the residuals \cite{Wu2023}.

Numerical integration provides a way to relate states at two distinct times through the governing equations. Raissi et al.\ incorporated high-order implicit Runge--Kutta schemes into discrete-time PINNs. For forward problems, they used large time steps to obtain solutions at later times. For inverse problems, they estimated unknown coefficients in the governing equations from observations at two time snapshots \cite{Raissi2019}. Zhai et al.\ embedded a network representing the rate of change of the state within the stages of the classical fourth-order Runge--Kutta method (RK4) to estimate parameters and predict the responses of nonlinear dynamical systems \cite{Zhai2023}.

In this study, we represent the state as a function of time using the same network architecture as in a standard continuous-time PINN. As an alternative to the pointwise differential residual, we examine a physics constraint that relates the network predictions at the two ends of an interval through a numerical state transition. Using the current parameter estimates, we advance the governing equations by one step from the predicted state at the start of the interval and compare the result with the network prediction at the end. As the interval shrinks, the difference between the endpoint prediction and the numerically integrated state, divided by the interval length, approaches the differential residual of a standard PINN at the starting time. For a finite interval, however, numerical integration can produce an endpoint discrepancy even for the true trajectory and parameter values. Because this discrepancy contributes to the training loss, the choice of integrator may affect parameter estimation. The influence of discretization error on parameter estimates has also been documented for statistical estimation methods \cite{Shoji1998,Jimenez2020}.

In studies published in 1992 and 1993, Ozaki used local linearization (LL) for the identification and filtering of continuous-time nonlinear systems \cite{Ozaki1992,Ozaki1993}. LL linearizes the governing equations at the beginning of each step and advances the resulting local affine system using a matrix exponential. When the step size is large relative to the decay time scale, RK4 can amplify a component that should decay. With an exact matrix exponential, LL is A-stable and reproduces the decay of the linear test equation exactly for any step size. This property motivates considering LL for constraints that relate states across relatively long intervals. Jimenez et al.\ analyzed conditions under which LL preserves dynamical properties of the original system \cite{Jimenez2002AMC}, and Jimenez derived an augmented-matrix formulation that also applies when the Jacobian is singular \cite{Jimenez2002}. In the numerical integration literature, Hochbruck et al.\ analyzed exponential Rosenbrock-type methods in 2009 \cite{Hochbruck2009}. For autonomous systems, the basic exponential Rosenbrock--Euler update coincides with the LL update when the matrix exponential is evaluated exactly.

LL has global order two. At larger step sizes, the departure of the nonlinear trajectory from its local affine approximation within a single step can become appreciable. De la Cruz et al.\ introduced locally linearized Runge--Kutta (LLRK) methods that correct for this departure and analyzed their convergence and stability \cite{DeLaCruz2006,DeLaCruz2013}. Using RK4 for the correction gives LLRK4, which retains the matrix-exponential treatment of the local affine dynamics and achieves global order four under appropriate smoothness and numerical accuracy conditions. We therefore investigate whether combining local linearization with a nonlinear correction allows parameters to be estimated accurately at larger collocation intervals without additional observations.

{\rightskip=0pt plus 3em\relax We compare standard PINNs, PINNs+RK4, PINNs+LL, and PINNs+LLRK4 using the same observations, network architecture, and training protocol. Comparing standard PINNs with PINNs+RK4 assesses the effect of replacing the differential residual at each point with a residual based on the change in state across an interval. Comparing PINNs+LL with PINNs+LLRK4 assesses the contribution of the nonlinear correction. Comparing PINNs+RK4 with PINNs+LLRK4 allows us to assess how the choice between these two fourth-order integrators affects parameter estimation.\par}

Following earlier studies by Ozaki and colleagues \cite{Ozaki1992,Ozaki1993,Ozaki2000}, we use a cubic decay model, the Van der Pol oscillator, and the Lorenz system. These three autonomous systems of ordinary differential equations (ODEs) exhibit decay, self-sustained oscillations, and chaos, respectively. We observe one state variable in each model and vary the observation and collocation intervals independently at three observation-noise levels. We compare parameter-estimation success rates, median errors, and error variability across trials. In the main experiments, we set the integration step size equal to the interval between adjacent collocation points so that all four methods can be compared on a common collocation grid. For selected sampling conditions, we then hold both intervals fixed and vary the integration step size independently. Finally, we assess how well the estimated parameters reproduce trajectories within the observation window and, for the cubic and Van der Pol models, predict their evolution beyond it.

\section{Methods}
\label{sec:methods}

\subsection{Physics-informed neural networks (PINNs)}
\label{sec:standard-pinn}

An autonomous dynamical system can be written as
\begin{equation}
 \frac{d\boldsymbol{x}(t)}{dt}
 =\boldsymbol{f}(\boldsymbol{x}(t);\boldsymbol{\theta}),
 \qquad \boldsymbol{x}(t)\in\mathbb{R}^{d},\quad 0\leq t\leq T,
 \label{eq:ode}
\end{equation}
where the functional form of $\boldsymbol{f}$ is known and the parameter vector $\boldsymbol{\theta}\in\mathbb{R}^{p}$ is unknown. At observation times $t_i=i\varDelta t_{\mathrm{data}}$, a scalar measurement is available:
\begin{equation}
 y_i=\boldsymbol{c}^{\mathsf T}\boldsymbol{x}(t_i)+\varepsilon_i,
 \qquad i=0,\ldots,N_{\mathrm{data}}-1,
 \label{eq:observation}
\end{equation}
with a known observation vector $\boldsymbol{c}$, observation noise $\varepsilon_i$, and $N_{\mathrm{data}}$ observations. The aim is to estimate $\boldsymbol{\theta}$ together with a continuous representation of the state trajectory, including unobserved state variables when $d>1$.

A neural network $\boldsymbol{u}_{\boldsymbol{w}}(t)\in\mathbb{R}^{d}$ represents the state trajectory, with trainable weights and biases collected in $\boldsymbol{w}$. Following the PINN formulation \cite{Raissi2019}, parameter estimation combines agreement with the observations and satisfaction of Eq.~\eqref{eq:ode}. The data loss is
\begin{equation}
 \mathcal{L}_{\mathrm{data}}=
 \frac{1}{N_{\mathrm{data}}}\sum_{i=0}^{N_{\mathrm{data}}-1}
 \left(\boldsymbol{c}^{\mathsf T}\boldsymbol{u}_{\boldsymbol{w}}(t_i)-y_i\right)^2.
 \label{eq:data-loss}
\end{equation}
Let $s_j=j\varDelta t_{\mathrm{colloc}}$, $j=0,\ldots,N_{\mathrm{colloc}}-1$, denote the collocation times within $[0,T]$, where $N_{\mathrm{colloc}}$ is the number of collocation points. Standard PINNs use the following differential residual and corresponding physics loss
\begin{align}
 \boldsymbol{r}_{\mathrm{PINN}}(s_j)
 &=\frac{d\boldsymbol{u}_{\boldsymbol{w}}}{dt}(s_j)
   -\boldsymbol{f}(\boldsymbol{u}_{\boldsymbol{w}}(s_j);\boldsymbol{\theta}),
 \label{eq:pinn-residual}\\
 \mathcal{L}_{\mathrm{phys}}^{\mathrm{PINN}}
 &=\frac{1}{dN_{\mathrm{colloc}}}
   \sum_{j=0}^{N_{\mathrm{colloc}}-1}
   \|\boldsymbol{r}_{\mathrm{PINN}}(s_j)\|_2^2.
 \label{eq:pinn-physics-loss}
\end{align}
The first term in Eq.~\eqref{eq:pinn-residual} is the instantaneous rate of change of the network trajectory, and the second is the rate prescribed by the governing equations at the predicted state. Standard PINNs minimize the difference between these rates at each collocation point. Here, $\varDelta t_{\mathrm{colloc}}$ denotes the time interval between adjacent collocation points. Standard PINNs evaluate the differential residual at these points using automatic differentiation, without performing numerical integration.

All four methods minimize
\begin{equation}
 \mathcal{L}(\boldsymbol{w},\boldsymbol{\theta})
 =\mathcal{L}_{\mathrm{phys}}
  +\lambda_{\mathrm{data}}\mathcal{L}_{\mathrm{data}},
 \qquad \lambda_{\mathrm{data}}>0.
 \label{eq:total-loss}
\end{equation}
Both terms are mean squared residuals in the original state coordinates, without division by the observation-noise variance or componentwise residual standardization. The factor $\lambda_{\mathrm{data}}$ weights the data term. No separate penalty enforces the noise-free initial state: the observed state variable at $t=0$ enters through the noisy measurement in Eq.~\eqref{eq:data-loss}.

Time $t$ is measured in the units of each benchmark model, without assigning a physical unit such as seconds. Let $T$ denote the final stored time, which is also the duration of the observation window starting at $t=0$. The normalized time $t/T$ maps the start and end of this window to 0 and 1, respectively, giving the network a common input range across records of different durations. Derivatives in the differential residual are taken with respect to the original model time $t$. We use Fourier features to mitigate spectral bias, the tendency of multilayer perceptrons to learn low-frequency components more readily than high-frequency components \cite{Tancik2020}. We draw the frequencies once per trial and keep them fixed during training. The mapping is defined by
\begin{equation}
 \boldsymbol{\gamma}(t)=
 \begin{pmatrix}
  \sin(2\pi\boldsymbol{b}t/T)\\
  \cos(2\pi\boldsymbol{b}t/T)
 \end{pmatrix},
 \qquad b_k\sim\mathcal{N}(0,s_B^2).
 \label{eq:fourier-features}
\end{equation}
Here, $s_B$ denotes the standard deviation of the Gaussian distribution from which the Fourier frequencies $b_k$ are drawn.
A fully connected network with hyperbolic tangent hidden activations and a linear output layer maps these features to $d$ outputs. A fixed affine transformation converts the outputs to state coordinates,
\begin{equation}
 \boldsymbol{u}_{\boldsymbol{w}}(t)
 =\bar y\boldsymbol{1}_{d}
  +s_y\boldsymbol{g}_{\boldsymbol{w}}(\boldsymbol{\gamma}(t)),
 \label{eq:network-scaling}
\end{equation}
where $\bar y$ and $s_y$ are the sample mean and standard deviation of the available scalar observations. The same observed-data scale is applied to every output, including unobserved state variables. When computing the time derivative of the predicted trajectory, automatic differentiation accounts for the time normalization, Fourier feature mapping, and output scaling.

The benchmark parameters are constrained to be positive using
\begin{equation}
 \theta_k=\theta_{k,\mathrm{init}}\exp(\rho_k),
 \qquad k=1,\ldots,p,
 \label{eq:positive-parameters}
\end{equation}
where $\theta_{k,\mathrm{init}}>0$ is the starting estimate and $\rho_k$ is initialized at zero. The network variables and $\boldsymbol{\rho}$ are optimized jointly by automatic differentiation and Adam updates \cite{Kingma2015}, with separate learning rates. Network dimensions, learning rates, initialization settings, training budgets, and evaluation criteria are specified in Section~\ref{sec:training-evaluation}.

\subsection{Physics constraints based on numerical state transitions}
\label{sec:transition-constraints}

\begingroup\emergencystretch=2em\relax Standard PINNs compare instantaneous rates of change at each time through Eq.~\eqref{eq:pinn-residual}. The three transition-based methods (PINNs+RK4, PINNs+LL, and PINNs+LLRK4) retain the same data loss and compare average rates of change over a single integration step of size $h$. Starting from the network prediction at $s_j$, the governing equations are integrated for one step, and the resulting state is compared with the network prediction at $s_j+h$ (Fig.~\ref{fig:physics-constraints}).

\begin{figure}[!htbp]
 \centering
 \includegraphics[width=\linewidth]{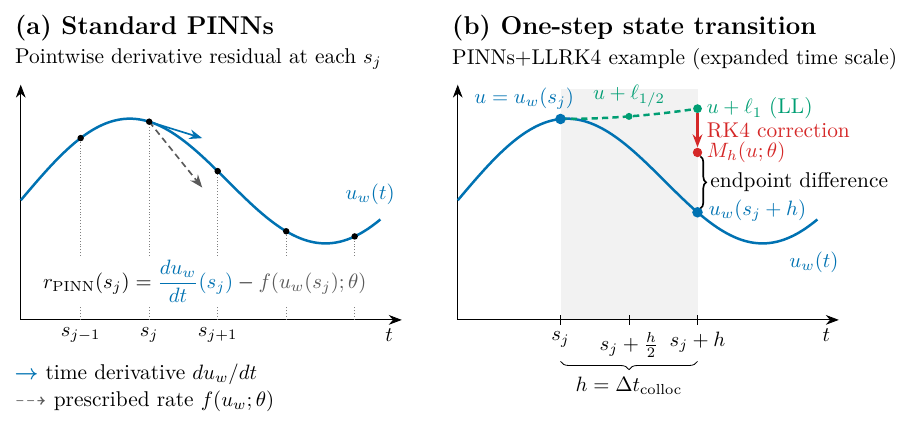}
 \caption{Physics constraints used for parameter estimation. (a) Standard PINNs compare the time derivative of the network prediction with the rate prescribed by the governing equations at each collocation point. (b) In PINNs+LLRK4, an RK4 correction is added to the local affine solution. The corrected state is then compared with the network prediction at $s_j+h$.}
 \label{fig:physics-constraints}
\end{figure}

The numerical solution is not recursively propagated across the complete observation window during loss evaluation. The one-step~transition~map~$\mathcal{M}_h$ defines the numerical state transition from the network prediction at $s_j$ to the integrated state at $s_j+h$. The transition residual can then be written as
\begin{equation}
 \begin{aligned}
 \boldsymbol{r}_{\mathcal{M}}(s_j)
 &=\frac{\boldsymbol{u}_{\boldsymbol{w}}(s_j+h)
          -\boldsymbol{u}_{\boldsymbol{w}}(s_j)}{h}\\
 &\quad-\frac{\mathcal{M}_h(\boldsymbol{u}_{\boldsymbol{w}}(s_j);\boldsymbol{\theta})
          -\boldsymbol{u}_{\boldsymbol{w}}(s_j)}{h}\\
 &=\frac{\boldsymbol{u}_{\boldsymbol{w}}(s_j+h)
  -\mathcal{M}_h(\boldsymbol{u}_{\boldsymbol{w}}(s_j);\boldsymbol{\theta})}{h},
 \qquad j\in\mathcal{I}_h,
 \end{aligned}
 \label{eq:transition-residual}
\end{equation}\endgroup
where $\mathcal{I}_h=\{j:s_j+h\leq T\}$ and $N_h=|\mathcal{I}_h|$. The first two fractions represent the average rates of change of the network trajectory and the numerically integrated dynamics, respectively. Division by $h$ gives this residual the same units as the differential residual of standard PINNs. The three transition-based methods differ in the integrator used to construct $\mathcal{M}_h$. The corresponding physics loss is
\begin{equation}
 \mathcal{L}_{\mathrm{phys}}^{\mathcal{M}}
 =\frac{1}{dN_h}\sum_{j\in\mathcal{I}_h}
  \|\boldsymbol{r}_{\mathcal{M}}(s_j)\|_2^2.
 \label{eq:transition-physics-loss}
\end{equation}
For a consistent transition map and a smooth network trajectory, the two average rates approach their corresponding instantaneous rates as $h\to0$. The transition residual therefore approaches the differential residual of standard PINNs:
\begin{equation}
 \boldsymbol{r}_{\mathcal{M}}(t)
 =\frac{d\boldsymbol{u}_{\boldsymbol{w}}}{dt}(t)
  -\boldsymbol{f}(\boldsymbol{u}_{\boldsymbol{w}}(t);\boldsymbol{\theta})
  +O(h).
 \label{eq:residual-limit}
\end{equation}
The losses need not coincide at finite $h$, because the numerical transition map introduces discretization error. Along a sufficiently smooth exact solution with the true parameters, the transition residual equals the one-step discretization error divided by $h$ and is therefore $O(h^2)$ for LL and $O(h^4)$ for RK4 and LLRK4, assuming exact matrix exponentials where applicable \cite{DeLaCruz2006,DeLaCruz2013}. The global order of the underlying integrator does not determine an order for parameter-estimation bias: parameter recovery also depends on the observation conditions, parameter identifiability, and optimization.

In the main experiments, we varied the observation and collocation intervals independently and used the same collocation-point locations for all four methods under each sampling condition. The three transition-based methods allow the integration step size $h$ to be chosen independently of the collocation interval. For a fair comparison, we restricted each transition to a single interval of the shared collocation grid by setting
\begin{equation}
 h=\varDelta t_{\mathrm{colloc}}.
 \label{eq:coupled-spacing}
\end{equation}
Standard PINNs evaluate the differential residual at all $N_{\mathrm{colloc}}$ points, whereas the three transition-based methods evaluate transition residuals over the $N_{\mathrm{colloc}}-1$ intervals between adjacent points.

In the step-size experiments (Section~\ref{sec:h-sweep-results}), we varied $h$ independently while holding the observation and collocation intervals fixed. In both sets of experiments, we evaluated each transition in one integration step of size $h$, without internal substeps.

\subsection{PINNs with local linearization (PINNs+LL)}
\label{sec:pinn-ll}

Local linearization approximates the vector field around the state at the beginning of each integration interval \cite{Ozaki1993}. Its distinction from explicit Euler is the approximation made within that interval. For a starting state $\boldsymbol{u}$ and an integration step size $h$, explicit Euler holds the vector field at its initial value, giving the transition map
\begin{equation}
 \mathcal{M}^{\mathrm{Euler}}_h(\boldsymbol{u};\boldsymbol{\theta})
 =\boldsymbol{u}+h\boldsymbol{f}(\boldsymbol{u};\boldsymbol{\theta}).
 \label{eq:euler-map}
\end{equation}
LL instead retains the first-order dependence of the vector field on the state and solves the resulting affine ODE using a matrix exponential, following the local linear discretization described by de la Cruz et al.\ \cite{DeLaCruz2013}. This accounts for changes in the rate of evolution as the state moves within the step. With exact matrix exponentials, LL solves the local affine approximation exactly; the approximation to the original nonlinear dynamics still introduces discretization error. To define the LL map, let
\begin{equation}
 \boldsymbol{f}_0=\boldsymbol{f}(\boldsymbol{u};\boldsymbol{\theta}),
 \qquad
 \boldsymbol{J}_0=
 \left.\frac{\partial\boldsymbol{f}}{\partial\boldsymbol{x}}
 \right|_{\boldsymbol{x}=\boldsymbol{u}}.
 \label{eq:local-jacobian}
\end{equation}
The local approximation satisfies
\begin{equation}
 \frac{d\boldsymbol{v}(s)}{ds}
 =\boldsymbol{f}_0+\boldsymbol{J}_0
   (\boldsymbol{v}(s)-\boldsymbol{u}),
 \qquad \boldsymbol{v}(0)=\boldsymbol{u}.
 \label{eq:local-linear-ode}
\end{equation}
Its solution defines the increment and the LL transition map,
\begin{align}
 \boldsymbol{\ell}(s)
 &=\int_0^s \exp((s-\tau)\boldsymbol{J}_0)\boldsymbol{f}_0\,d\tau,
 \label{eq:ll-increment}\\
 \mathcal{M}^{\mathrm{LL}}_h(\boldsymbol{u};\boldsymbol{\theta})
 &=\boldsymbol{u}+\boldsymbol{\ell}(h).
 \label{eq:ll-map}
\end{align}
For nonsingular $\boldsymbol{J}_0$, the increment can also be expressed as
\begin{equation}
 \boldsymbol{\ell}(h)
 =\boldsymbol{J}_0^{-1}
  \left(\exp(h\boldsymbol{J}_0)-\boldsymbol{I}\right)\boldsymbol{f}_0.
 \label{eq:ll-inverse-form}
\end{equation}
If $\boldsymbol{J}_0$ is ill-conditioned, computing its inverse in Eq.~\eqref{eq:ll-inverse-form} can be inaccurate. Direct evaluation of $\exp(h\boldsymbol{J}_0)-\boldsymbol{I}$ can cause cancellation when $\lVert h\boldsymbol{J}_0\rVert$ is small. We therefore use Jimenez's augmented-matrix exponential formulation \cite{Jimenez2002}, which also applies to singular Jacobians and takes the following form for an autonomous deterministic system.
\begin{equation}
 \boldsymbol{A}_0=
 \begin{pmatrix}
  \boldsymbol{J}_0 & \boldsymbol{f}_0\\
  \boldsymbol{0}^{\mathsf T} & 0
 \end{pmatrix},
 \qquad
 \exp(s\boldsymbol{A}_0)=
 \begin{pmatrix}
  \exp(s\boldsymbol{J}_0) & \boldsymbol{\ell}(s)\\
  \boldsymbol{0}^{\mathsf T} & 1
 \end{pmatrix}.
 \label{eq:augmented-exponential}
\end{equation}
Here, $s$ denotes elapsed time within a step. Setting $s=h$ gives $\boldsymbol{\ell}(h)$ as the first $d$ entries of the last column of $\exp(h\boldsymbol{A}_0)$. The general argument $s$ also allows evaluation at $s=h/2$, which is required for the intermediate stages of LLRK4 (Section~\ref{sec:pinn-llrk4}).

For numerical evaluation, we use a Taylor approximation of degree $n$ with scaling and squaring:
\begin{equation}
 \begin{aligned}
 \widehat{\boldsymbol{E}}(s)
 &=\left[\sum_{k=0}^{n}\frac{(s\boldsymbol{A}_0/2^m)^k}{k!}\right]^{2^m},\\
 \widehat{\ell}_i(s)
 &=\bigl[\widehat{\boldsymbol{E}}(s)\bigr]_{i,d+1},\qquad i=1,\ldots,d.
 \end{aligned}
 \label{eq:exponential-implementation}
\end{equation}
Hats distinguish numerical approximations from the exact matrix exponential and increment. Scaling reduces the norm of the matrix argument to limit the Taylor truncation error. Repeated squaring then approximates the exponential of the original matrix. In all experiments, we fixed the Taylor degree at $n=8$ and the number of squarings at $m=8$. The resulting matrix additions and multiplications support automatic differentiation and batched evaluation.

The Jacobian is recomputed at each transition starting state. Numerical evaluation introduces matrix-exponential approximation and roundoff errors. PINNs+LL uses $\mathcal{M}_h=\mathcal{M}^{\mathrm{LL}}_h$ from Eq.~\eqref{eq:ll-map}. The shared loss is defined in Section~\ref{sec:transition-constraints}. Gradients propagate through both network predictions, the vector field, and its Jacobian.

\subsection{PINNs with Runge--Kutta integration (PINNs+RK4)}
\label{sec:pinn-rk4}

PINNs+RK4 uses the classical four-stage Runge--Kutta map. For the starting state $\boldsymbol{u}$, its stages are
\begin{align}
 \boldsymbol{k}_1&=\boldsymbol{f}(\boldsymbol{u};\boldsymbol{\theta}),\nonumber\\
 \boldsymbol{k}_2&=\boldsymbol{f}(\boldsymbol{u}+\tfrac{h}{2}\boldsymbol{k}_1;\boldsymbol{\theta}),\nonumber\\
 \boldsymbol{k}_3&=\boldsymbol{f}(\boldsymbol{u}+\tfrac{h}{2}\boldsymbol{k}_2;\boldsymbol{\theta}),\nonumber\\
 \boldsymbol{k}_4&=\boldsymbol{f}(\boldsymbol{u}+h\boldsymbol{k}_3;\boldsymbol{\theta}),
 \label{eq:rk4-stages}
\end{align}
and
\begin{equation}
 \mathcal{M}^{\mathrm{RK4}}_h(\boldsymbol{u};\boldsymbol{\theta})
 =\boldsymbol{u}+\frac{h}{6}
 (\boldsymbol{k}_1+2\boldsymbol{k}_2+2\boldsymbol{k}_3+\boldsymbol{k}_4).
 \label{eq:rk4-map}
\end{equation}
This map is substituted into Eqs.~\eqref{eq:transition-residual} and \eqref{eq:transition-physics-loss}. Intermediate stages are computed from the vector field, rather than from additional network outputs or observations.

\subsection{PINNs with locally linearized Runge--Kutta (PINNs+LLRK4)}
\label{sec:pinn-llrk4}

LLRK methods supplement the solution of the locally linearized system with a numerical correction for the remaining nonlinear dynamics \cite{DeLaCruz2006}. Write the exact solution of Eq.~\eqref{eq:ode} with initial state $\boldsymbol{x}(0)=\boldsymbol{u}$ as
\begin{equation}
 \boldsymbol{x}(s)=\boldsymbol{u}+\boldsymbol{\ell}(s)+\boldsymbol{\eta}(s),
 \qquad \boldsymbol{\eta}(0)=\boldsymbol{0},
 \label{eq:llrk-decomposition}
\end{equation}
where $\boldsymbol{\ell}$ is defined in Eq.~\eqref{eq:ll-increment}. Differentiating Eq.~\eqref{eq:llrk-decomposition} and using $d\boldsymbol{\ell}/ds=\boldsymbol{f}_0+\boldsymbol{J}_0\boldsymbol{\ell}(s)$ gives the correction equation
\begin{equation}
 \frac{d\boldsymbol{\eta}}{ds}
 =\boldsymbol{f}_{\mathrm{corr}}(s,\boldsymbol{\eta})
 :=\boldsymbol{f}(\boldsymbol{u}+\boldsymbol{\ell}(s)+\boldsymbol{\eta};\boldsymbol{\theta})
   -\boldsymbol{f}_0-\boldsymbol{J}_0\boldsymbol{\ell}(s).
 \label{eq:correction-ode}
\end{equation}
Applying classical RK4 to this auxiliary equation yields the implemented correction. Since $\boldsymbol{f}_{\mathrm{corr}}(0,\boldsymbol{0})=\boldsymbol{0}$, the first stage vanishes. With $\boldsymbol{\ell}_{1/2}=\boldsymbol{\ell}(h/2)$ and $\boldsymbol{\ell}_1=\boldsymbol{\ell}(h)$, the remaining stages are
\begin{align}
 \boldsymbol{\eta}_2
 &=\boldsymbol{f}(\boldsymbol{u}+\boldsymbol{\ell}_{1/2};\boldsymbol{\theta})
   -\boldsymbol{f}_0-\boldsymbol{J}_0\boldsymbol{\ell}_{1/2},\nonumber\\
 \boldsymbol{\eta}_3
 &=\boldsymbol{f}(\boldsymbol{u}+\boldsymbol{\ell}_{1/2}
        +\tfrac{h}{2}\boldsymbol{\eta}_2;\boldsymbol{\theta})
   -\boldsymbol{f}_0-\boldsymbol{J}_0\boldsymbol{\ell}_{1/2},\nonumber\\
 \boldsymbol{\eta}_4
 &=\boldsymbol{f}(\boldsymbol{u}+\boldsymbol{\ell}_1
        +h\boldsymbol{\eta}_3;\boldsymbol{\theta})
   -\boldsymbol{f}_0-\boldsymbol{J}_0\boldsymbol{\ell}_1.
 \label{eq:llrk4-stages}
\end{align}
The transition map is
\begin{equation}
 \mathcal{M}^{\mathrm{LLRK4}}_h(\boldsymbol{u};\boldsymbol{\theta})
 =\boldsymbol{u}+\boldsymbol{\ell}_1
  +\frac{h}{6}(2\boldsymbol{\eta}_2+2\boldsymbol{\eta}_3+\boldsymbol{\eta}_4).
 \label{eq:llrk4-map}
\end{equation}
In the implementation, $\widehat{\boldsymbol{E}}(h/2)$ is computed once using Eq.~\eqref{eq:exponential-implementation}; the first $d$ entries of its last column give the half-step increment, and those of its square give the full-step increment. The evaluation at $h/2$ supplies the midpoint stages of LLRK4.

PINNs+LLRK4 uses this map to evaluate the physics loss in Eq.~\eqref{eq:transition-physics-loss}. The frozen Jacobian is maintained throughout each step. For an affine vector field, the correction vanishes and the map reduces to LL, up to numerical errors.

\subsection{Benchmark dynamical systems and data generation}
\label{sec:benchmarks}

The benchmarks comprise a scalar decaying system, a two-dimensional oscillator with one observed state variable, and a three-dimensional chaotic system with one observed state variable. For each model, we generated the observations used by all four methods from a single deterministic reference trajectory.

We computed this trajectory using the adaptive-step Dormand--Prince embedded Runge--Kutta method of orders four and five, with both relative and absolute tolerances set to $10^{-12}$. To allow subsampling at different observation intervals, we stored the trajectory at equally spaced times $t_k^{\mathrm{ref}}=k\delta t_{\mathrm{ref}}$ over $[0,T]$, including both endpoints, giving $N_{\mathrm{ref}}=T/\delta t_{\mathrm{ref}}+1$ stored points.
The storage interval $\delta t_{\mathrm{ref}}$ specifies the sampling of the reference trajectory; it is distinct from the adaptive internal steps of the solver, the observation interval $\varDelta t_{\mathrm{data}}$, the collocation interval $\varDelta t_{\mathrm{colloc}}$, and the integration step size $h$ used for learning.

For each model, define the root mean square (RMS) of the noise-free observed state variable and the observation-noise standard deviation as
\begin{equation}
 R_y=\left[\frac{1}{N_{\mathrm{ref}}}
  \sum_{k=0}^{N_{\mathrm{ref}}-1}
  \left(\boldsymbol{c}^{\mathsf T}\boldsymbol{x}^{\mathrm{ref}}_k\right)^2
 \right]^{1/2},
 \qquad \sigma_\varepsilon=\nu R_y,
 \label{eq:noise-level}
\end{equation}
where $\nu\in\{0.01,0.03,0.10\}$. For each trial $q=1,\ldots,Q$, we generated independent standard Gaussian values $\xi_k^{(q)}$ on the complete reference grid. For each observation interval $\varDelta t_{\mathrm{data}}$, noisy observations were constructed by selecting every $k_d$th stored state and its corresponding Gaussian value, starting at $t=0$:
\begin{equation}
 y_i^{(q)}=\boldsymbol{c}^{\mathsf T}\boldsymbol{x}^{\mathrm{ref}}_{i\,k_d}
       +\nu R_y \xi_{i\,k_d}^{(q)},
 \qquad k_d=\varDelta t_{\mathrm{data}}/\delta t_{\mathrm{ref}}.
 \label{eq:noise-subsampling}
\end{equation}
Noise was added only to the observed state variable. All tested observation intervals were integer multiples of the storage interval, so no additional interpolation was used when selecting observations. The noise amplitude was based on the RMS of the full noise-free observed trajectory, not on the standard deviation of a sparsely sampled series. 

Within each trial, the same noise realization was shared across methods and sampling conditions at common observation times. The four methods also shared the same Fourier frequencies, initial network weights, and initial parameter values. Neither the reference trajectory nor the known noise amplitude was supplied to the loss function. The network scaling in Eq.~\eqref{eq:network-scaling} uses only the selected noisy observations.

Observation and collocation points were placed at their respective intervals, starting at $t=0$ and ending at the last point not exceeding $T$. At collocation points, physics residuals were evaluated from network predictions without supplying the simulated state values.

For each model, the observation window was chosen to capture its characteristic dynamics and was shared across all four methods.

\subsubsection{Cubic model}
\label{sec:cubic-model}

The scalar system is
\begin{equation}
 \dot x=-a x^3,\qquad a^{\ast}=1,\qquad x(0)=3.
 \label{eq:cubic-system}
\end{equation}
The choice $a^{\ast}=1$ follows the cubic example of Ozaki \cite{Ozaki1993} and provides a normalized reference value: for any $a>0$, the time transformation $\tau=at$ reduces the equation to $dx/d\tau=-x^3$. The initial value $x(0)=3$ gives a rapidly varying early segment, allowing the comparison to probe the treatment of nonlinear decay at large integration step sizes. The state variable $x$ was directly observed, so the observation vector was $\boldsymbol{c}=1$. The parameter $a$ was estimated from the noisy scalar observations. The analytical solution,
\begin{equation}
 x(t)=\frac{x(0)}{\sqrt{1+2a x(0)^2t}},
 \label{eq:cubic-solution}
\end{equation}
describes a rapid initial decrease followed by algebraic decay. The observation window was $t\in[0,T]$ with $T=2$. With storage interval $\delta t_{\mathrm{ref}}=0.0005$, the simulation record contained $N_{\mathrm{ref}}=4001$ time points, including both endpoints. The local Jacobian is $J(x)=-3ax^2$.

The sampling sweep used $\varDelta t_{\mathrm{colloc}}\in\{0.05,0.10,0.15,0.20,0.25,0.30\}$ and $\varDelta t_{\mathrm{data}}\in\{0.1,0.3,0.5,\ldots,1.9\}$, forming a $6\times10$ grid of sampling conditions.

\subsubsection{Van der Pol oscillator}
\label{sec:vdp-model}

The oscillator is written as
\begin{equation}
 \ddot x-\alpha(1-x^2)\dot x+\beta x=0.
 \label{eq:vdp-second-order}
\end{equation}
With state ordering $\boldsymbol{x}=(v,x)^{\mathsf T}$, where $v=\dot x$ (the bold symbol denotes the state vector and the scalar $x$ the position), the vector field and its Jacobian are
\begin{equation}
 \begin{aligned}
  \boldsymbol{f}(\boldsymbol{x};\alpha,\beta)
  &=\begin{pmatrix}\alpha(1-x^2)v-\beta x\\v\end{pmatrix},\\[3pt]
  \boldsymbol{J}(\boldsymbol{x};\alpha,\beta)
  &=\begin{pmatrix}\alpha(1-x^2)&-2\alpha xv-\beta\\1&0\end{pmatrix}.
 \end{aligned}
 \label{eq:vdp-field}
\end{equation}
The true parameters are $(\alpha^{\ast},\beta^{\ast})=(3,25)$, and the reference initial state is $(v(0),x(0))=(1,1)$. The observed state variable was position $x$, with observation vector $\boldsymbol{c}=(0,1)^{\mathsf T}$; velocity was reconstructed through the network and the dynamical constraints. Both $\alpha$ and $\beta$ were estimated.

In the Van der Pol example of Ozaki \cite{Ozaki1993}, $\alpha=3$ and the linear restoring term has unit coefficient ($\beta=1$). We retained $\alpha=3$ and increased $\beta$ to $25$ to strengthen the linear restoring force relative to nonlinear damping.

The observation window was $t\in[0,T]$ with $T=4.5$. With storage interval $\delta t_{\mathrm{ref}}=0.001$, the simulation record contained $N_{\mathrm{ref}}=4501$ time points, including both endpoints. The record included the initial adjustment and approximately $3.5$ oscillation cycles. Subsampling this record at $\varDelta t_{\mathrm{data}}=0.03$ yielded 151 observations.

The $13\times6$ grid of sampling conditions used
\[
 \begin{aligned}
  \varDelta t_{\mathrm{colloc}}&\in\{0.02,0.05,0.075,0.10,0.11,\ldots,0.18,0.20\},\\
  \varDelta t_{\mathrm{data}}&\in\{0.03,0.05,0.10,0.20,0.40,0.60\}.
 \end{aligned}
\]
We tested collocation intervals from $0.10$ to $0.18$ in increments of $0.01$ because preliminary experiments indicated that the methods differed in their parameter-estimation success rates in this range.

\subsubsection{Lorenz system}
\label{sec:lorenz-model}

For the Lorenz system \cite{Lorenz1963}, the state vector is $\boldsymbol{x}(t)=(x(t),y(t),z(t))^{\mathsf T}$. Only $x(t)$ was observed, so the scalar measurement in Eq.~\eqref{eq:observation} is $y_i=x(t_i)+\varepsilon_i$, with $\boldsymbol{c}=(1,0,0)^{\mathsf T}$. The dynamics are
\begin{equation}
 \begin{aligned}
  \dot{x}&=a(y-x),\\
  \dot{y}&=rx-y-xz,\\
  \dot{z}&=xy-bz,
 \end{aligned}
 \qquad
 \boldsymbol{\theta}^{\ast}=(a^{\ast},b^{\ast},r^{\ast})^{\mathsf T}
 =(10,8/3,28)^{\mathsf T}.
 \label{eq:lorenz-system}
\end{equation}
These are the classical chaotic parameter values of the Lorenz system \cite{Lorenz1963}, selected to assess parameter recovery and reconstruction of unobserved state variables in a standard chaotic benchmark. The Jacobian is
\begin{equation}
 \boldsymbol{J}=
 \begin{pmatrix}
  -a&a&0\\
  r-z&-1&-x\\
  y&x&-b
 \end{pmatrix}.
 \label{eq:lorenz-jacobian}
\end{equation}
All three parameters and the full state trajectory were estimated.

We integrated the Lorenz system from $(0,1,0)^{\mathsf T}$, discarded the first 50 dimensionless time units as burn-in, and stored the subsequent reference trajectory at intervals of $\delta t_{\mathrm{ref}}=0.001$. The observation window of length $T=11$ contained $N_{\mathrm{ref}}=11001$ stored points. During this window, the trajectory made repeated turns within each lobe of the attractor and switched between lobes several times.

The $8\times8$ grid of sampling conditions used $\varDelta t_{\mathrm{colloc}}\in\{0.025,\allowbreak 0.050,\allowbreak\ldots,\allowbreak 0.200\}$ and $\varDelta t_{\mathrm{data}}\in\{0.05,\allowbreak 0.10,\allowbreak\ldots,\allowbreak 0.40\}$. The unobserved state variables $y$ and $z$ were not included in the data loss, even when their reference trajectories are displayed for illustration.

\subsection{Training protocol and evaluation criteria}
\label{sec:training-evaluation}

All networks had four hidden layers of 64 neurons each. We drew 64 Fourier frequencies from the distribution in Eq.~\eqref{eq:fourier-features} with $s_B=2$. Each frequency contributed one sine and one cosine input, giving 128 inputs in total. We set the data-loss weight to $\lambda_{\mathrm{data}}=10$ throughout because this value was among the better-performing settings for parameter estimation in the Lorenz experiments of Wu, Yang, and Kou \cite{Wu2026}.

We used Glorot uniform initialization for the network weights \cite{Glorot2010} and set all biases to zero. Training comprised 8000 full-batch Adam updates, using all selected observations and physics residuals at each update. Initial learning rates were $10^{-3}$ for network weights and biases and $3\times10^{-2}$ for the log-parameters; both were halved after every 2000 updates. No early stopping was used, and parameter estimates were not selected from intermediate updates based on their true parameter errors.

We used single precision for network training and physics residual evaluation.

Each combination of model, method, noise level, and sampling intervals was evaluated in $Q=20$ trials. We chose 20 trials to balance computational cost and the stability of the comparisons. At 3\% noise, we compared success rates based on 20, 30, and 50 trials for three sampling conditions per model. Among method pairs with different success rates at 20 trials, we observed no rank reversals at 30 or 50 trials.

The initial value of each estimated parameter was generated using an independent random draw as follows:
\begin{equation}
 \theta_{k,\mathrm{init}}=\theta_{k,0}\exp(U_k),
 \qquad U_k\sim\mathcal{U}(-\log 2,\log 2),
 \label{eq:initial-parameter-distribution}
\end{equation}
with centers $\boldsymbol{\theta}_0=0.7$, $(2,15)^{\mathsf T}$, and $(8,2,25)^{\mathsf T}$ for the cubic, Van der Pol, and Lorenz models, respectively.

At the end of training, we computed the largest absolute relative error among the parameters estimated in trial $q$. Expressed as a percentage, this error is
\begin{equation}
 E_{\max}^{(q)}=100\max_{1\leq k\leq p}
 \frac{|\widehat\theta_k^{(q)}-\theta_k^{\ast}|}{|\theta_k^{\ast}|}.
 \label{eq:maximum-parameter-error}
\end{equation}
Parameter recovery in a trial is successful when $E_{\max}^{(q)}$ is finite and does not exceed 5; consequently, every estimated parameter must be within 5\% of its true value. The success rate is the number of successful trials divided by 20, expressed as a percentage. Nonfinite estimates count as failures.

For each combination of model, method, noise level, and sampling intervals, we summarized the typical error by the median of $E_{\max}$ across the 20 trials and the variability across trials by its sample standard deviation $s_E$. All final errors under the reported sampling conditions were finite. We calculated $s_E$ as
\begin{equation}
 s_E=\left[\frac{1}{Q-1}\sum_{q=1}^{Q}
       (E_{\max}^{(q)}-\overline E_{\max})^2\right]^{1/2},
 \qquad \overline E_{\max}=\frac{1}{Q}\sum_{q=1}^{Q}E_{\max}^{(q)}.
 \label{eq:error-standard-deviation}
\end{equation}

For the trajectory comparisons in Section~\ref{sec:reconstruction}, we recomputed each reference trajectory with the true parameters and integrated the same model with each set of estimated parameters. For the cubic and Van der Pol models, we used a variable-step, variable-order Adams--Bashforth--Moulton predictor--corrector method with relative and absolute tolerances of $10^{-13}$ and $10^{-14}$, respectively, and a maximum step of $0.002$. We checked the trajectories with the Dormand--Prince method using the same tolerances and a maximum step of $0.001$, and also compared the cubic trajectories with the analytical solution. For Lorenz, we used multiple-precision Taylor-series integration with the saved double-precision initial state and parameter values. We used 50-digit arithmetic, Taylor order 40, and a step of $0.01$, and checked the trajectories using 60 digits, order 36, and a step of $0.02$.

We developed and reviewed the code with assistance from ChatGPT, Codex, and Claude, and also used ChatGPT and Codex to help us check the data and write scripts to plot the stored numerical results.

\section{Results}
\label{sec:results}

We first compare the parameter-estimation performance of the four methods across the three benchmark models. We then examine how the integration step size affects parameter recovery at fixed sampling intervals and how well trajectories computed with the estimated parameters reproduce the reference trajectories within and beyond the observation window.

\subsection{Success rates and parameter errors across the three models}
\label{sec:success-rates}

\begin{figure}[!htp]
 \centering
 \includegraphics[width=\linewidth,height=0.65\textheight,keepaspectratio]{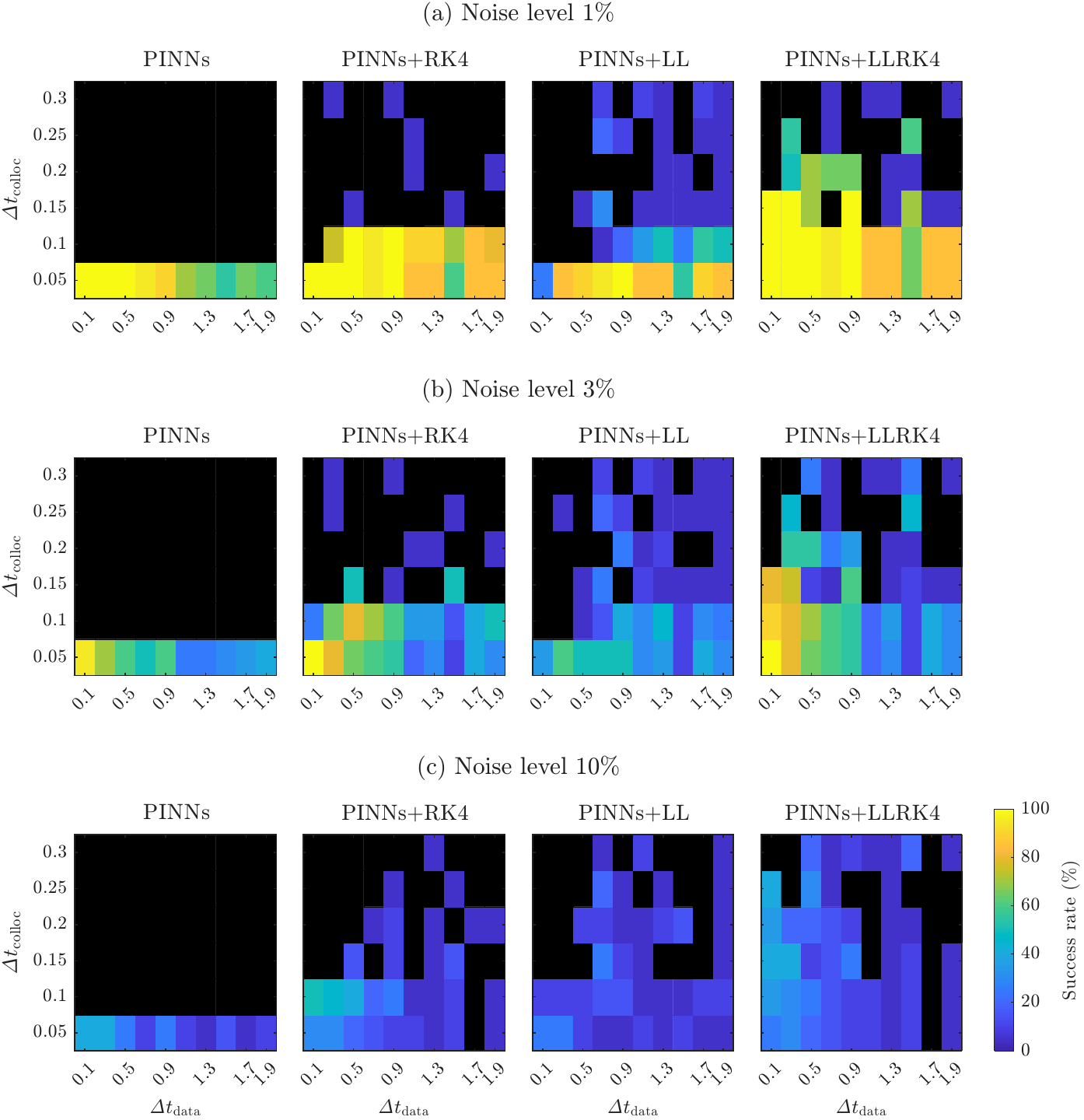}
 \caption{Cubic-model parameter-estimation success rates. Each cell shows the percentage of 20 trials with a relative parameter error within 5\%. Rows (a)--(c) correspond to noise levels 1\%, 3\%, and 10\%; columns correspond to the four methods. The horizontal and vertical axes show the observation and collocation intervals, respectively. All panels share the 0--100\% color scale, with black denoting zero success.}
 \label{fig:cubic-success}
\end{figure}

\begin{figure}[p]
 \centering
 \includegraphics[width=\linewidth]{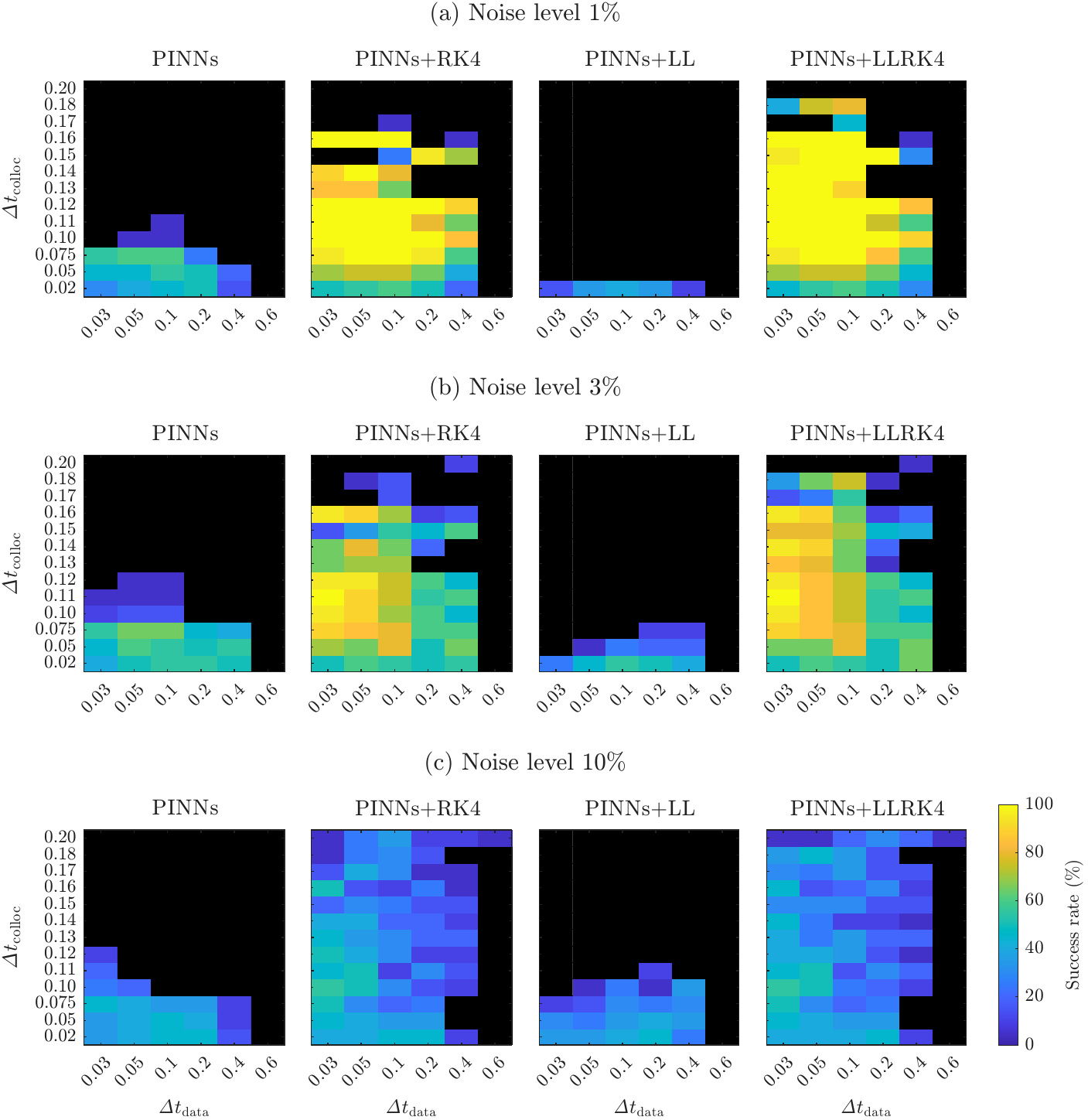}
 \caption{Van der Pol parameter-estimation success rates based on observations of position $x$ alone. Each cell shows the percentage of 20 trials in which both parameters $(\alpha,\beta)$ have relative errors within 5\%. Layout and color conventions follow Fig.~\ref{fig:cubic-success}. The numerical axis values are nonuniformly spaced, but cells are displayed at equally spaced positions.}
 \label{fig:vdp-success}
\end{figure}

\begin{figure}[p]
 \centering
 \includegraphics[width=\linewidth]{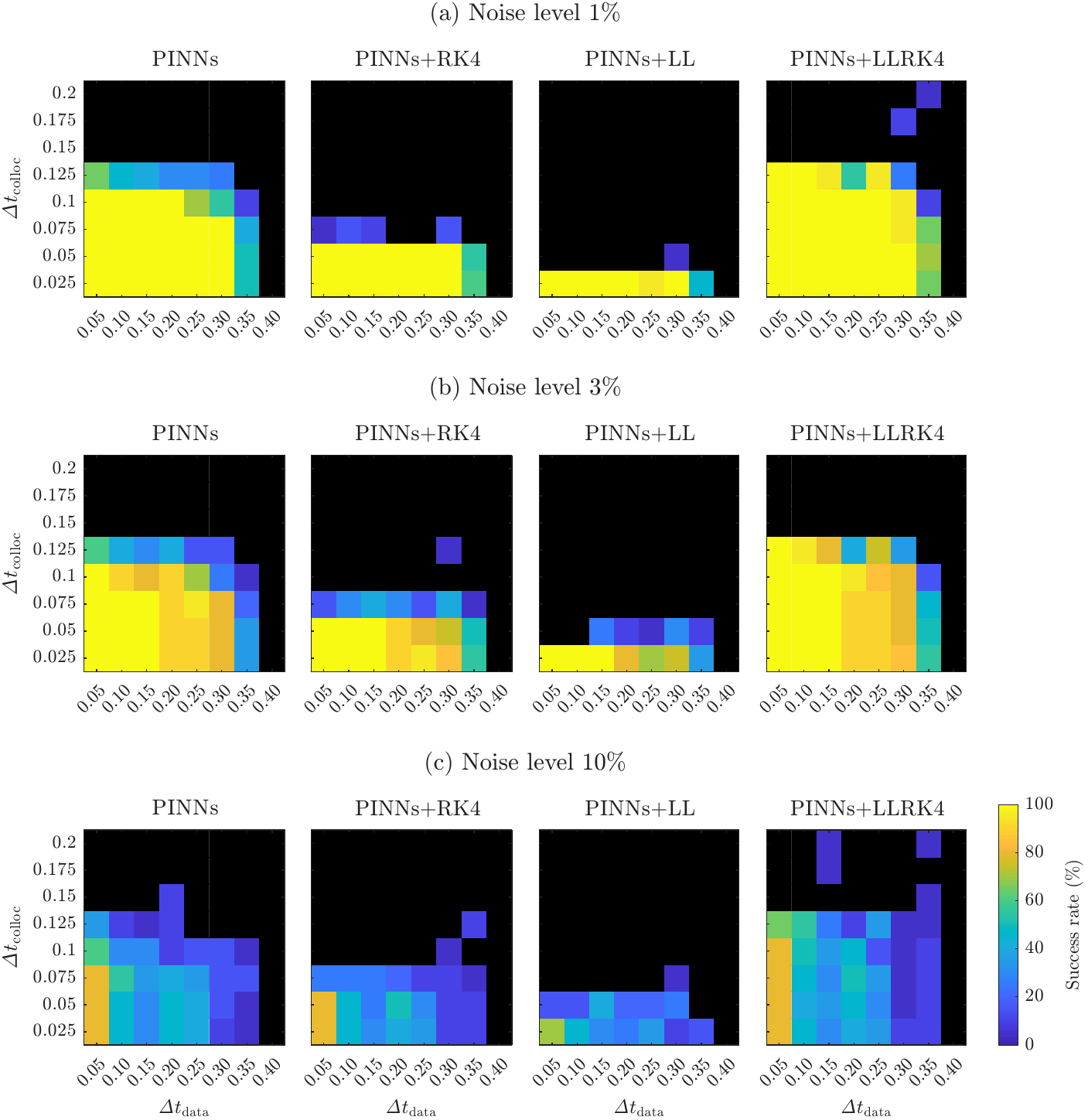}
 \caption{Lorenz parameter-estimation success rates based on observations of $x$ alone. Each cell shows the percentage of 20 trials in which all three parameters $(a,b,r)$ have relative errors within 5\%. Layout and color conventions follow Fig.~\ref{fig:cubic-success}.}
 \label{fig:lorenz-success}
\end{figure}

\begingroup\emergencystretch=2em\relax For each model and noise level, we counted the combinations of observation and collocation intervals with a success rate of at least 50\% (10 or more of 20 trials). PINNs+LLRK4 had the highest count in seven of the nine comparisons (Figs.~\ref{fig:cubic-success}--\ref{fig:lorenz-success}). At 10\% noise, PINNs+RK4 had the highest count for the cubic model (one condition versus none for PINNs+LLRK4) and the Van der Pol oscillator (six versus four). High success rates became less common as observation noise increased. The relative performance of the other three methods varied by model.\par\endgroup

For the cubic model, standard PINNs recovered the parameter only at the smallest collocation interval ($\varDelta t_{\mathrm{colloc}}=0.05$) at all three noise levels (Fig.~\ref{fig:cubic-success}). PINNs+LLRK4 maintained higher success rates than the other methods over a range of larger collocation intervals. Even with only two observations per trial, PINNs+RK4 and PINNs+LLRK4 each estimated the cubic decay coefficient $a$ to within 5\% of its true value in at least 65\% of trials at each of the five observation intervals from 1.1 to 1.9 (Fig.~\ref{fig:cubic-success}(a), 1\% noise, collocation interval 0.10). For the Van der Pol oscillator and the Lorenz system, successful recovery with PINNs+LL was largely confined to small collocation intervals (Figs.~\ref{fig:vdp-success} and~\ref{fig:lorenz-success}).

For the Van der Pol oscillator, PINNs+RK4 generally ranked second to PINNs+LLRK4 (Fig.~\ref{fig:vdp-success}). At 1\% and 3\% noise, both methods often achieved higher success rates at intermediate collocation intervals than at the smallest interval when compared at the same observation interval. At 1\% noise, both methods maintained high success rates at intermediate collocation intervals even when the observation interval was as large as 0.40. At the widest observation interval (0.60), only about two position measurements were available per oscillation cycle, and success rates were at most 5\% across all four methods and all three noise levels. At 1\% noise and an observation interval of 0.03, success rates at successive collocation intervals of 0.14, 0.15, 0.16, and 0.17 were 90\%, 0\%, 100\%, and 0\% for PINNs+RK4 and 100\%, 95\%, 100\%, and 0\% for PINNs+LLRK4 (Fig.~\ref{fig:vdp-success}(a)). At an observation interval of 0.20, both methods showed a peak at a collocation interval of 0.15, with zero success at the adjacent intervals of 0.14 and 0.16. At 1\% noise and $h=\varDelta t_{\mathrm{colloc}}=0.15$, increasing the observation interval from 0.10 to 0.40 reversed the ranking, with success rising from 25\% to 70\% for PINNs+RK4 and falling from 100\% to 30\% for PINNs+LLRK4.

\begingroup\emergencystretch=2em\relax
For the Lorenz system, standard PINNs generally ranked second to PINNs+LLRK4 (Fig.~\ref{fig:lorenz-success}). At each noise level, among the sampling conditions where the two methods differed in success rate, PINNs+LLRK4 more often achieved the higher rate. This difference was particularly clear at 1\% noise along the row for $\varDelta t_{\mathrm{colloc}}=0.125$. At the widest observation interval (0.40), none of the four methods estimated all three Lorenz parameters to within 5\% of their true values in any trial, even at the finest collocation interval (0.025).\par\endgroup

\clearpage

\begin{figure}[!htp]
 \centering
 \includegraphics[width=\linewidth,height=0.62\textheight,keepaspectratio]{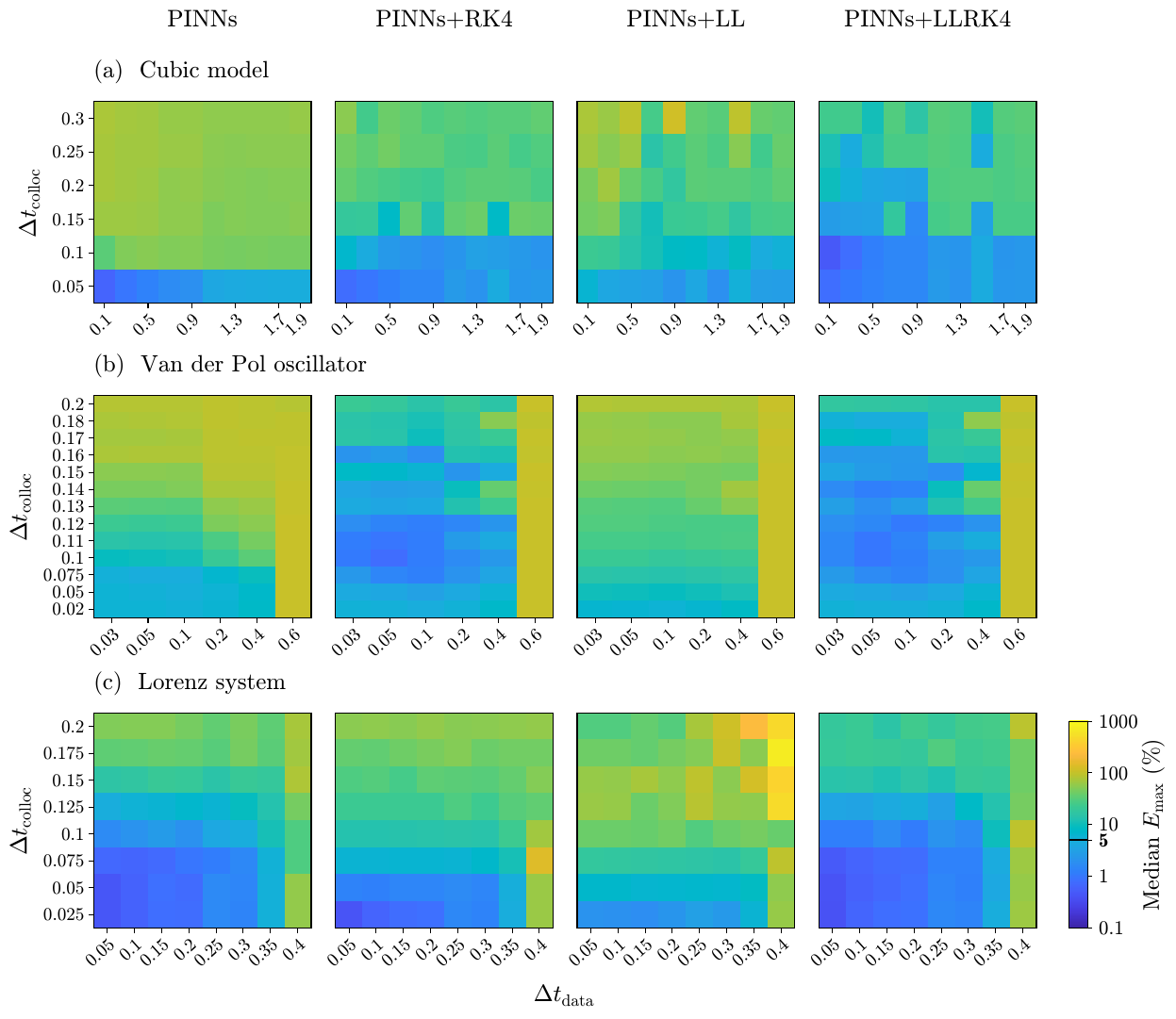}
 \caption{Median maximum relative parameter error $E_{\max}$ across 20 trials per cell at 1\% observation noise. All panels use a common logarithmic color scale. The black line on the color bar marks the 5\% threshold used to classify individual trials. The sampling grids and method order match Figs.~\ref{fig:cubic-success}--\ref{fig:lorenz-success}.}
 \label{fig:error-median}
\end{figure}

Figure~\ref{fig:error-median} shows the median $E_{\max}$ at 1\% observation noise. For each model, the median error was at least 25\% in more than half of the cells with a 0\% success rate. For the cubic model, the median error for standard PINNs exceeded 30\% at every sampling condition except those with the smallest collocation interval. For the Van der Pol oscillator, the median errors for all four methods ranged from approximately 80\% to 100\% across the collocation intervals at the widest observation interval ($\varDelta t_{\mathrm{data}}=0.60$). For the Lorenz system, median errors reached several hundred percent for PINNs+LL when both intervals were large.

\clearpage

\begin{figure}[!htp]
 \centering
 \includegraphics[width=\linewidth,height=0.54\textheight,keepaspectratio]{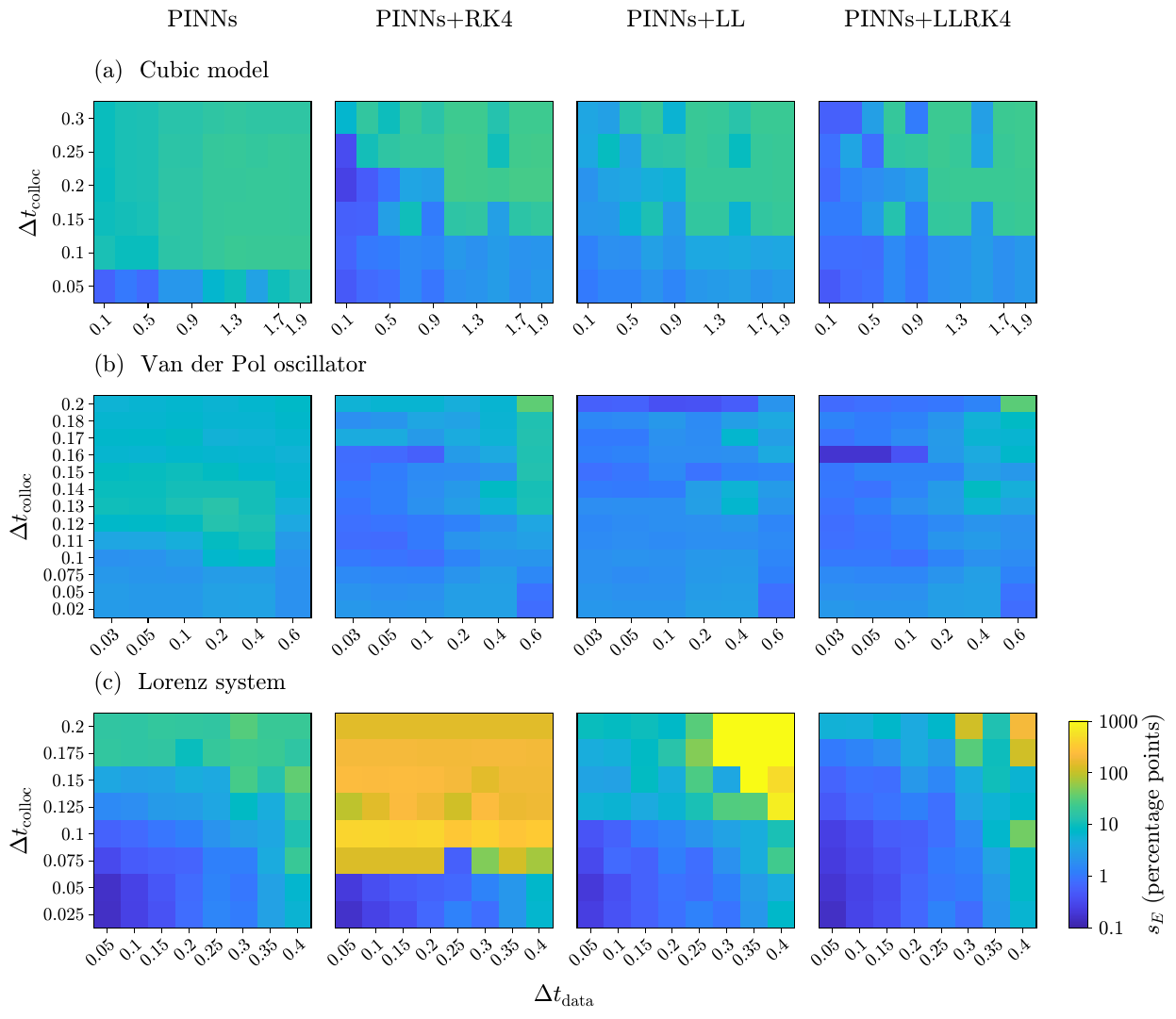}
 \caption{Sample standard deviation of the maximum relative parameter error $E_{\max}$ across 20 trials at 1\% observation noise (Eq.~\eqref{eq:error-standard-deviation}). The common logarithmic color scale saturates at 1,000 percentage points. The sampling grids and method order match Figs.~\ref{fig:cubic-success}--\ref{fig:lorenz-success}.}
 \label{fig:error-variability}
\end{figure}

Figure~\ref{fig:error-variability} shows how the errors varied across trials. With both intervals set to 0.10, cubic PINNs+RK4, Van der Pol PINNs+LL, and Lorenz PINNs+RK4 all had 0\% success at 1\% noise. For cubic PINNs+RK4 and Van der Pol PINNs+LL, the errors clustered around medians of 6.68\% and 18.21\%, respectively ($s_E=0.6$ and $1.9$ percentage points). For Lorenz PINNs+RK4, the median was 12.62\%. Eighteen trials had errors of approximately 12--13\%, and two exceeded 1,300\%, raising $s_E$ to 409 percentage points.

Figures~\ref{fig:error-median} and~\ref{fig:error-variability} show that even when no trial met the 5\% criterion, the median parameter error could lie just above the threshold or exceed it by a wide margin. In some conditions, errors were similar across trials, whereas in others a few trials with extreme errors accounted for much of the variability.

\clearpage

\subsection{Effects of integration step size on parameter recovery}
\label{sec:h-sweep-results}

For a fair comparison on a common collocation grid, the main experiments fixed $h=\varDelta t_{\mathrm{colloc}}$ (Figs.~\ref{fig:cubic-success}--\ref{fig:lorenz-success}). Under five sampling conditions for which PINNs+LLRK4 achieved 100\% success at this step size and 1\% noise, we varied $r_h=h/\varDelta t_{\mathrm{colloc}}$ to determine whether this success rate persisted at other step sizes. In $(\varDelta t_{\mathrm{colloc}},\varDelta t_{\mathrm{data}})$ order, these were $(0.10,0.10)$ and $(0.15,0.10)$ for the cubic model in panels~(a,b), $(0.15,0.05)$ for Van der Pol in~(c), and $(0.125,0.05)$ and $(0.10,0.25)$ for Lorenz in~(e,f). We added the Van der Pol sampling condition $(0.02,0.05)$ in panel~(d) to test whether increasing $h$ could improve estimation with closely spaced collocation points.

\begin{figure}[!htp]
 \centering
 \includegraphics[width=\linewidth,height=0.67\textheight,keepaspectratio]{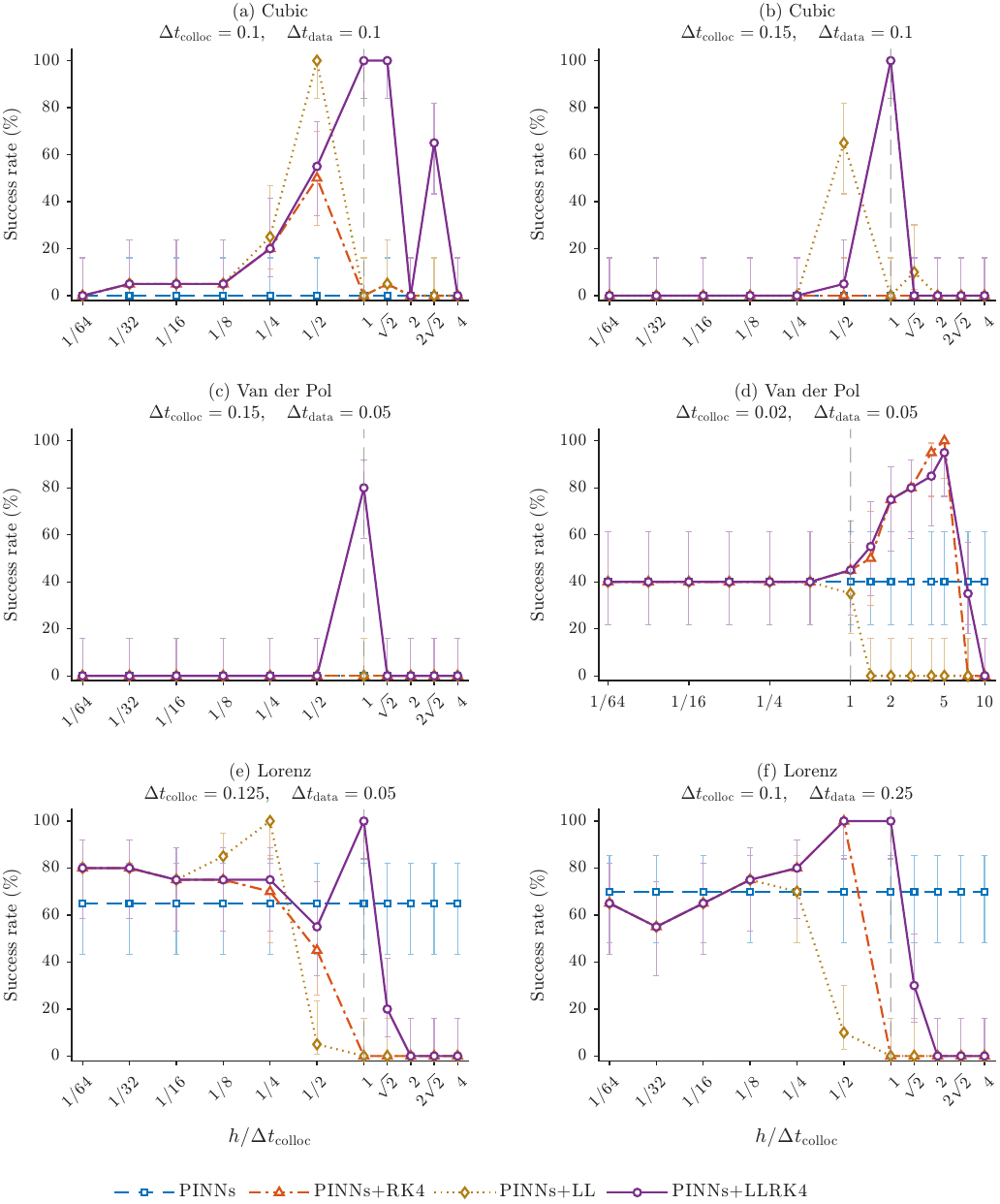}
 \caption{Parameter-estimation success rates as the integration step size varies at fixed collocation and observation intervals. Panels (a,b), (c,d), and (e,f) show the cubic, Van der Pol, and Lorenz models, respectively. Each condition uses 20 trials, 1\% noise, and 8000 training updates; error bars are pointwise 95\% Wilson intervals. The horizontal axis gives $r_h=h/\varDelta t_{\mathrm{colloc}}$. The dashed vertical line marks $r_h=1$, where the success rates match those in Figs.~\ref{fig:cubic-success}--\ref{fig:lorenz-success}. All panels include powers of two from $r_h=1/64$ to $4$, plus $\sqrt{2}$ and $2\sqrt{2}$. Panel (d) also includes $5$, $7.5$, and $10$. The number of eligible transition starts depends on $h$ (e.g., 30 at $h=0.15$ and 27 at $h=0.60$ in panel (c)). Symbols denote tested conditions, and connecting lines are visual guides.}
 \label{fig:h-sweep-success}
\end{figure}

\begin{figure}[p]
 \centering
 \includegraphics[width=\linewidth,height=0.78\textheight,keepaspectratio]{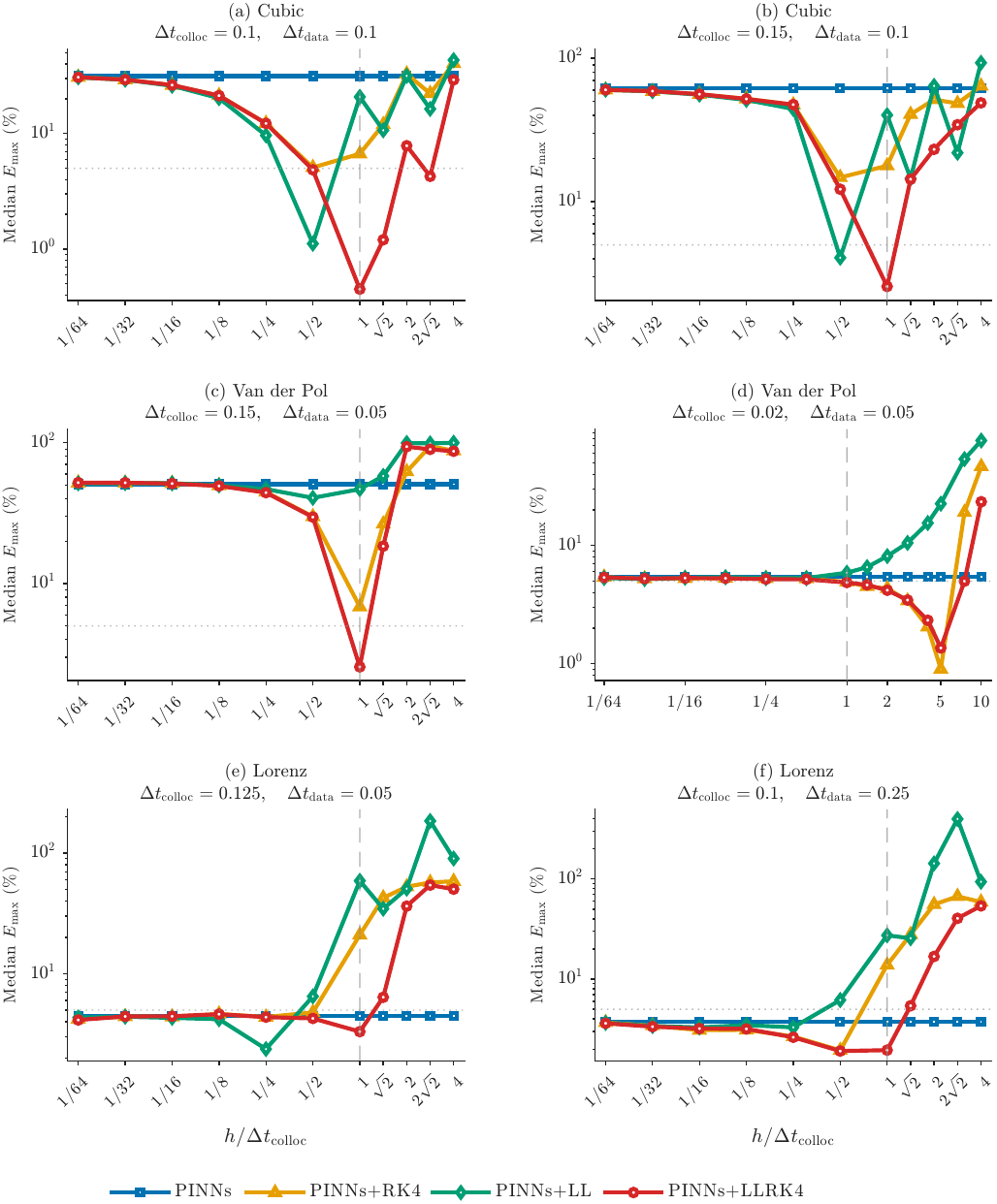}
 \caption{Median maximum relative parameter error $E_{\max}$ across the 20 trials used to compute each success rate in Fig.~\ref{fig:h-sweep-success}. Panels (a,b), (c,d), and (e,f) show the cubic, Van der Pol, and Lorenz models, respectively, with the same sampling conditions, method colors, and symbols as in that figure. Both axes are logarithmic. The dotted horizontal line marks the 5\% success criterion, and the dashed vertical line marks $r_h=h/\varDelta t_{\mathrm{colloc}}=1$.}
 \label{fig:h-sweep-median}
\end{figure}

For each $h$, we used all transition starts $s_j$ satisfying $s_j+h\leq T$ and the training protocol described in Section~\ref{sec:training-evaluation}. At $r_h=1$ we reused the results from the main experiments. Standard PINNs provided an $h$-independent reference. Figures~\ref{fig:h-sweep-success} and~\ref{fig:h-sweep-median} give success rates and median errors for the same trials.

At $r_h=1/64$, $1/32$, and $1/16$, success rates were 0--5\% in panels~(a--c), 40\% in~(d), and 55--80\% in~(e,f). Cubic PINNs+LL peaked at $r_h=1/2$ (95\% in~(a), 65\% in~(b)). In Lorenz, PINNs+LL reached 100\% at $r_h=1/4$ in~(e) and PINNs+RK4 reached 100\% at $r_h=1/2$ in~(f). At $r_h=1$, these rates fell to 0\%, while PINNs+LLRK4 achieved 100\% under all four conditions shown in panels~(a), (b), (e), and~(f).

Cubic PINNs+LLRK4 showed two peaks in panel~(a). Success was 100\% at $r_h=1$ and $\sqrt{2}$. At $r_h=2$, the median error rose to 7.84\% and no trial succeeded. At $r_h=2\sqrt{2}$, the median fell to 4.26\%, below the 5\% threshold, and success rose to 65\% (Figs.~\ref{fig:h-sweep-success}(a) and~\ref{fig:h-sweep-median}(a)). At $r_h=4$, success returned to 0\%. At $r_h=\sqrt{2}$, success was 0\% in~(b), 25\% in~(e), and 30\% in~(f).

In Van der Pol panel~(c), PINNs+LLRK4 achieved 100\% success at $r_h=1$ and 0\% at all other ratios tested. At $r_h=1$, PINNs+RK4 had 0\% success in both cubic panel~(a) and Van der Pol panel~(c), with median errors of 6.68\% and 6.84\%, respectively (Fig.~\ref{fig:h-sweep-median}(a,c)).

Under the Van der Pol sampling condition in panel~(d), all four methods had median errors just above the threshold (5.17--5.46\%) and success rates of 40--45\% for $r_h\leq1/2$. At $r_h=1$, PINNs+RK4 and PINNs+LLRK4 both had a success rate of 55\%. At this step size ($h=\varDelta t_{\mathrm{colloc}}=0.02$), every unsuccessful trial across the four methods underestimated the damping coefficient $\alpha$ by more than 5\%, while the estimate of $\beta$ was within 5\% of its true value. In each of these trials, the estimate of $\alpha$ was closer to its true value after 8000 updates than after 7900, suggesting that the fixed training budget may have limited the success rate under this condition. From $r_h=1$ to $5$, the median error fell from 4.92\% to 0.90\% for PINNs+RK4 and from 4.86\% to 1.36\% for PINNs+LLRK4 (Fig.~\ref{fig:h-sweep-median}(d)). Both success rates rose to 85\% at $r_h=4$ and reached 100\% only at $r_h=5$. At $r_h=7.5$, the rates fell to 0\% and 50\%, respectively, and at $r_h=10$ both were zero. At the same $h=0.15$ and $\varDelta t_{\mathrm{data}}=0.05$, PINNs+LLRK4 thus achieved 100\% in~(c) and 50\% in~(d).

\clearpage

\subsection{In-sample reconstruction and out-of-sample prediction}
\label{sec:reconstruction}

\begingroup\emergencystretch=2em\relax
The trajectory comparisons illustrate how the parameter errors of the four methods affected the reconstructed trajectories under the selected sampling conditions. For each model, we selected one sampling condition from the main experiments (1\% observation noise, $h=\varDelta t_{\mathrm{colloc}}$) at which PINNs+LLRK4 achieved a 100\% success rate. For each method, we selected the trial whose maximum relative parameter error $E_{\max}$ was closest to the median across the 20 trials. In the event of a tie, we selected the trial with the lower trial number. We computed the reference trajectory using the true parameters. For each model, all trajectories started from the true initial values of every state variable, including any unobserved during training.\par\endgroup

\subsubsection{Cubic model}
\label{sec:cubic-reconstruction}

\begin{figure}[p]
 \centering
 \includegraphics[width=\linewidth]{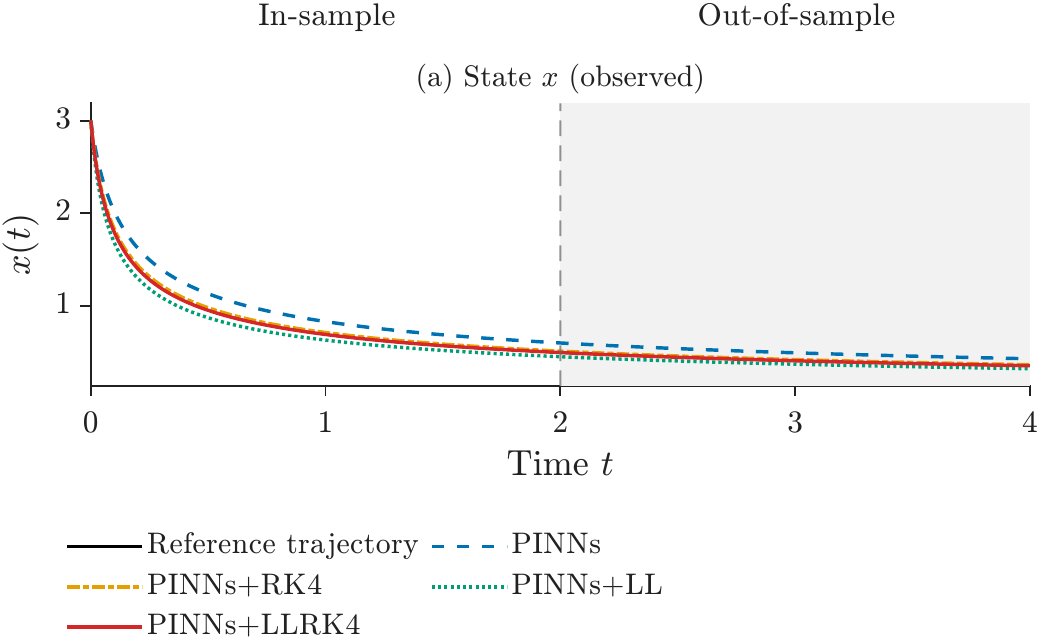}
 \caption{Cubic-model in-sample reconstruction and out-of-sample prediction at 1\% noise, $\varDelta t_{\mathrm{colloc}}=0.10$, and $\varDelta t_{\mathrm{data}}=0.10$. Each method uses the trial nearest the median $E_{\max}$ over 20 trials and the same true initial state. The respective $E_{\max}$ values for PINNs, PINNs+RK4, PINNs+LL, and PINNs+LLRK4 were 32.81\%, 6.56\%, 20.90\%, and 0.45\%. Black denotes the reference trajectory; colored curves are ODE solutions with estimated parameters. The observed state variable $x$ is shown. White and shaded regions denote in-sample ($0\leq t\leq2$) and out-of-sample ($2<t\leq4$), respectively. Integration is continuous across $T=2$ without resetting.}
 \label{fig:cubic-reconstruction}
\end{figure}

At 1\% noise and $\varDelta t_{\mathrm{colloc}}=\varDelta t_{\mathrm{data}}=0.10$, PINNs+LLRK4 gave the smallest median absolute relative error in the decay coefficient $a$ across 20 trials (0.45\%), followed by PINNs+RK4 (6.68\%), PINNs+LL (20.76\%), and standard PINNs (31.44\%). Figure~\ref{fig:cubic-reconstruction} shows how the representative estimates affected the trajectories within the observation window ($0\leq t\leq2$) and beyond it ($2<t\leq4$). In both intervals, the PINNs+LLRK4 trajectory nearly coincided with the reference. Underestimating $a$ led to visibly slower decay for standard PINNs and slightly slower decay for PINNs+RK4. Only PINNs+LL overestimated $a$, producing faster decay than the reference.

\subsubsection{Van der Pol oscillator}
\label{sec:vdp-reconstruction}

\begin{figure}[p]
 \centering
 \includegraphics[width=\linewidth]{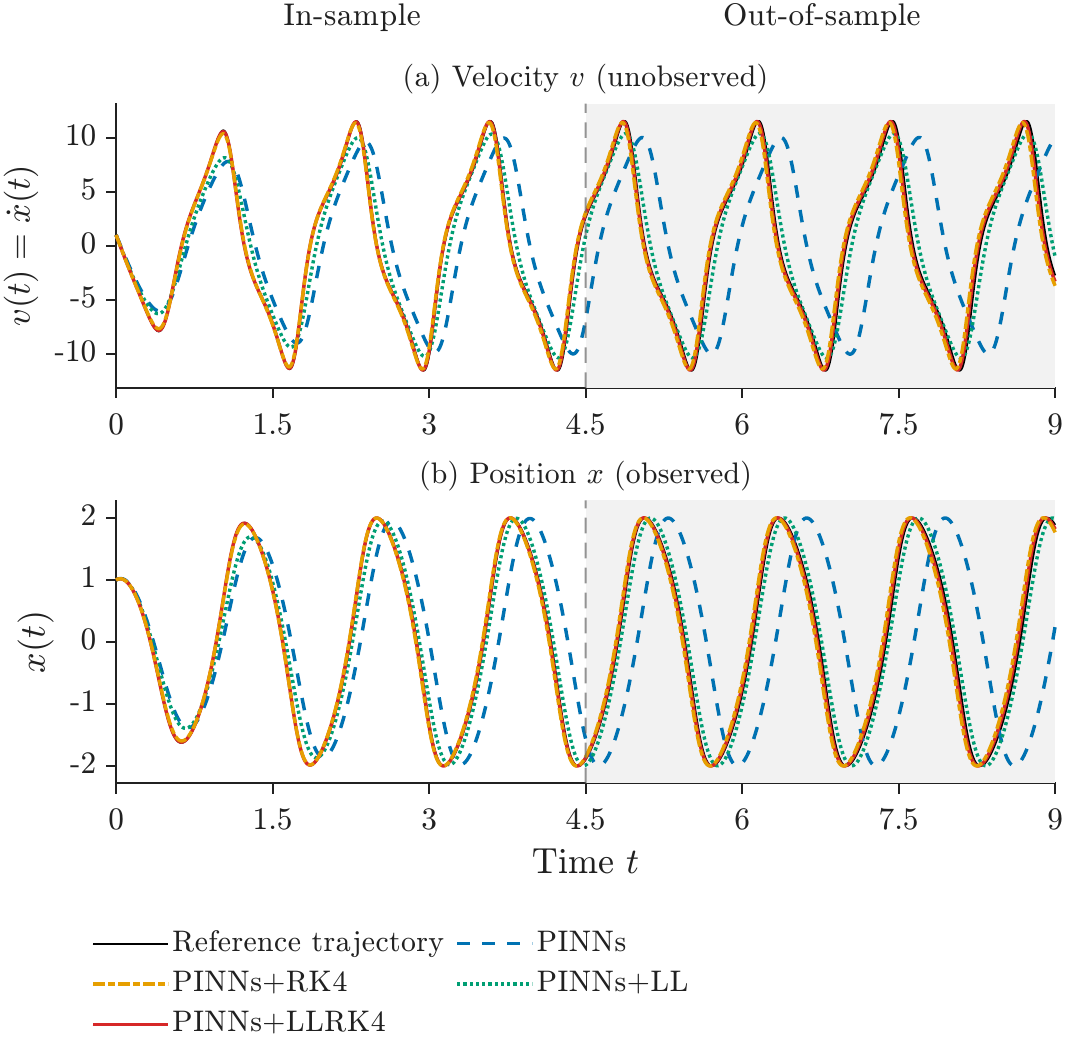}
 \caption{Van der Pol in-sample reconstruction and out-of-sample prediction at 1\% noise, $\varDelta t_{\mathrm{colloc}}=0.15$, and $\varDelta t_{\mathrm{data}}=0.05$. Each method uses the trial nearest the median $E_{\max}$ over 20 trials and the same true full initial state. The respective $E_{\max}$ values for PINNs, PINNs+RK4, PINNs+LL, and PINNs+LLRK4 were 49.94\%, 6.90\%, 46.78\%, and 2.58\%. Black denotes the reference trajectory; colored curves are ODE solutions with estimated parameters. Panels show the unobserved state variable $v$ (velocity) and the observed state variable $x$ (position). The PINNs+RK4 (orange dash-dotted) and PINNs+LLRK4 (red solid) trajectories nearly overlap at the scale shown. White and shaded regions denote in-sample ($0\leq t\leq4.5$) and out-of-sample ($4.5<t\leq9$), respectively. Integration is continuous across $T=4.5$ without resetting.}
 \label{fig:vdp-reconstruction}
\end{figure}

Figure~\ref{fig:vdp-reconstruction} shows differences in the timing and amplitude of the reconstructed oscillations in position and velocity at $\varDelta t_{\mathrm{colloc}}=0.15$ and $\varDelta t_{\mathrm{data}}=0.05$. We continued the integration from $T=4.5$ to $2T=9$ without additional observations. With standard PINNs, the peaks in both position and velocity occurred progressively later than in the reference trajectory, and the phase lag was largest in the out-of-sample interval. The PINNs+LL trajectory showed a much smaller phase lag, although the early velocity peaks were lower than the reference peaks. The PINNs+RK4 and PINNs+LLRK4 trajectories nearly overlapped and closely followed the reference for both the observed position and the unobserved velocity throughout both intervals.

\subsubsection{Lorenz system}
\label{sec:lorenz-reconstruction}

\begin{figure}[p]
 \centering
 \includegraphics[width=\linewidth,height=0.68\textheight,keepaspectratio]{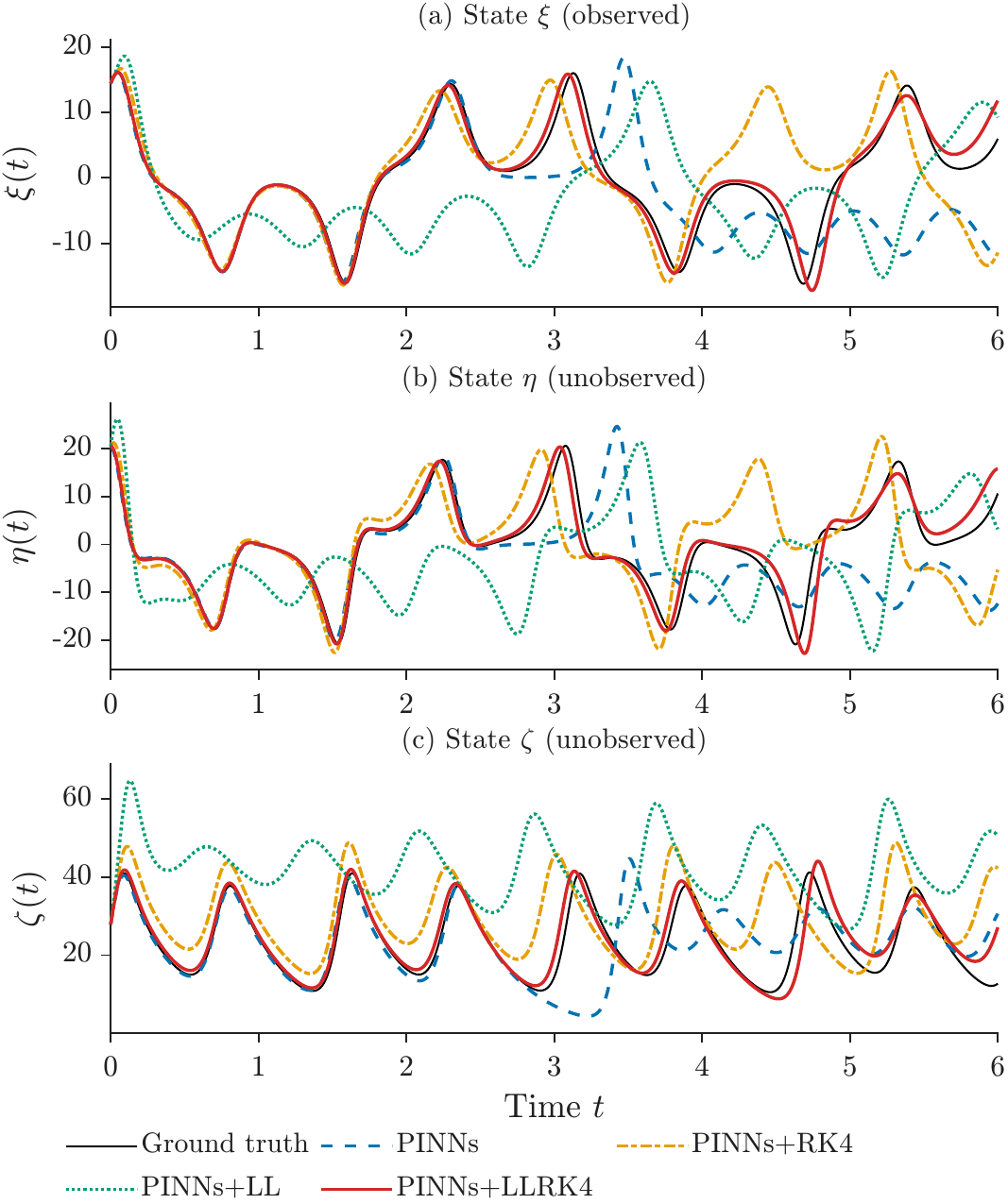}
 \caption{Lorenz in-sample ODE reconstruction over $0\leq t\leq6$ at 1\% noise, $\varDelta t_{\mathrm{colloc}}=0.125$, and $\varDelta t_{\mathrm{data}}=0.05$. Each method uses the trial nearest the median $E_{\max}$ over 20 trials and the same true full initial state. The respective $E_{\max}$ values for PINNs, PINNs+RK4, PINNs+LL, and PINNs+LLRK4 were 4.52\%, 21.03\%, 58.94\%, and 3.32\%. Black denotes the reference trajectory; colored curves are ODE solutions with estimated parameters. Panels show the observed state variable $x$ and the unobserved state variables $y$ and $z$.}
 \label{fig:lorenz-reconstruction}
\end{figure}

Because chaotic dynamics can amplify trajectory differences arising from small parameter errors, Fig.~\ref{fig:lorenz-reconstruction} shows the first six time units ($0\leq t\leq6$) of the observation window to illustrate how closely the reconstructed trajectories initially followed the reference. At $\varDelta t_{\mathrm{colloc}}=0.125$ and $\varDelta t_{\mathrm{data}}=0.05$, the representative PINNs+LLRK4 trajectory reproduced the main sequence of excursions in all three state variables over the displayed interval, although discrepancies became visible later. The PINNs+LL trajectory departed from the reference trajectory early, while the trajectories obtained with standard PINNs and PINNs+RK4 differed substantially from the reference in the timing and amplitude of later excursions. The comparison includes both unobserved state variables, $y$ and $z$, in addition to the observed state variable $x$.

\clearpage

\section{Discussion}
\label{sec:discussion}

Replacing the pointwise differential residual with an RK4 transition residual raised the parameter-estimation success rate under some Van der Pol sampling conditions and lowered it under some Lorenz sampling conditions (Figs.~\ref{fig:vdp-success} and~\ref{fig:lorenz-success}). In all three models, adding the nonlinear correction to local linearization enabled PINNs+LLRK4 to recover the parameters under sampling conditions where no PINNs+LL trial succeeded (Figs.~\ref{fig:cubic-success}--\ref{fig:lorenz-success}). Although RK4 and LLRK4 are both fourth-order methods, each gave a higher success rate than the other under some sampling conditions. The benefit of constraining the state change across an interval therefore depended on how that change was approximated.

A one-step approximation of the dynamics links the parameters being estimated to changes in the state over a finite interval, such as the amount of decay or the phase advance of an oscillation.
The accuracy of this one-step approximation matters because a numerical error in the transition produces a nonzero physics residual even for the true trajectory and parameters. During training, a change in the fitted parameters may partly compensate for that error. LLRK4 uses a matrix exponential to propagate the local affine approximation and an RK4 correction to account for the nonlinear departure from it. The A-stability and high-order convergence established by de la Cruz et al.~\cite{DeLaCruz2013} for the LLRK schemes they analyzed motivate this choice of integrator. In our application, each transition starts from a network prediction, so the relevant question is how accurately the map represents the change in state over that interval. Its ability to approximate this change even at moderately large step sizes may have contributed to the parameter-estimation performance of PINNs+LLRK4.

The integration step size $h$ determines the time interval over which the physics constraint acts and affects how accurately the integrator approximates the change in state over that interval. As $h$ decreases, the transition residual approaches the differential residual of standard PINNs (Section~\ref{sec:transition-constraints}). Consistent with this limit, at $r_h=h/\varDelta t_{\mathrm{colloc}}=1/64$, $1/32$, and $1/16$, the three transition-based methods had success rates close to those of standard PINNs under all six sampling conditions (Fig.~\ref{fig:h-sweep-success}). For the cubic model, reducing $r_h$ from $1$ to $1/2$ increased the success rate of PINNs+LL in panels~(a) and~(b). For the Lorenz system, reducing $r_h$ from $1$ to $1/4$ improved the success rate of PINNs+LL in panel~(e), while reducing it from $1$ to $1/2$ improved that of PINNs+RK4 in panel~(f). The two peaks in the success rate of PINNs+LLRK4 in panel~(a) show that a nonmonotonic response to step size can also occur in a system with monotonic decay.

On the dense Van der Pol collocation grid in Fig.~\ref{fig:h-sweep-success}(d), increasing $r_h$ from $1$ to $5$ while keeping the observation and collocation grids fixed raised the success rates of both PINNs+RK4 and PINNs+LLRK4 from 55\% to 100\%. Increasing $r_h$ further to $7.5$ lowered their success rates to 0\% and 50\%, respectively. The ratios $r_h=7.5$ in panel~(d) and $r_h=1$ in panel~(c) correspond to the same absolute step size $h$. The observation interval was also the same, yet PINNs+LLRK4 achieved 50\% success in panel~(d) and 100\% in panel~(c). Thus, the choice of step size for parameter estimation should take into account both the integrator and the spacing of the transition starting points.

For each of the three models, PINNs+LLRK4 recovered the parameters successfully under some sampling conditions with $h=\varDelta t_{\mathrm{colloc}}$. This choice connects adjacent collocation points and fixes $h$ once the grid has been chosen, saving the cost of retraining the network for several candidate step sizes. It therefore provides a practical starting point. Depending on the model and sampling conditions, tuning $h$ separately may therefore be worthwhile.

The observation interval determines which parts of the trajectory inform the parameter estimates. For the cubic decay model, two noise-free observations at distinct times determine the single decay coefficient. For the Van der Pol oscillator, observing position only about twice per cycle may have made it difficult to distinguish the effects of nonlinear damping and the restoring force on the waveform. For the Lorenz system, widely spaced observations of $x$ alone may have captured too little of the motion within and between the two lobes to distinguish the effects of the three parameters.

For the Van der Pol oscillator, increasing the observation interval reversed the ranking of PINNs+RK4 and PINNs+LLRK4 by success rate even though the collocation interval and $h$ remained fixed (Fig.~\ref{fig:vdp-success}). Changing the observation interval changes which measurements fall near a peak or on a rapidly changing part of the oscillation. The phases sampled by the observations may therefore help explain the reversal. Changing the collocation interval also changed both the integration step size and the phases of the oscillation at which the transition residuals were evaluated. These changes may have contributed to the nonmonotonic success rates of PINNs+RK4 and PINNs+LLRK4 in Fig.~\ref{fig:vdp-success}(a).

The Van der Pol trajectories in Fig.~\ref{fig:vdp-reconstruction} illustrate how parameter accuracy relates to prediction. In the representative PINNs+RK4 trial, the relative error in the damping coefficient was 6.9\%, above the 5\% threshold for successful parameter estimation. Even with this error, the position and velocity predicted from the true initial state closely followed the reference throughout the out-of-sample interval.

Simulation-based success-rate maps can guide the choice of observation and collocation intervals when planning an experiment. For densely sampled data, they can also indicate how far the observations can be subsampled to reduce the training burden while retaining the desired parameter-estimation accuracy.

We compared four PINN formulations trained in single precision, with one observed state variable per system and a common network architecture, data-loss weight, and number of training updates. For the three systems studied here, the augmented matrices were at most $4 \times 4$, and training with PINNs+LLRK4 was feasible across the full range of sampling conditions. The cost of evaluating the Jacobian and matrix exponential warrants further study in higher-dimensional systems. Future work could clarify how discretization error and the training process each contribute to differences in parameter-estimation accuracy across methods and to changes in success rate as the integration step size varies.

\section{Conclusions}
\label{sec:conclusions}
We examined how the choice of physics constraint affects the estimation of parameters in nonlinear dynamical systems from noisy observations of a single state variable. The three models exhibited decay, oscillations, and chaos. Under the common training protocol, PINNs+LLRK4 had the most sampling conditions with a success rate of at least 50\% for all three models at 1\% and 3\% noise. At 10\% noise, each method achieved a success rate of at least 50\% under only a few sampling conditions. PINNs+LLRK4 reached this threshold under the most conditions for the Lorenz system, while PINNs+RK4 did so for the cubic model and the Van der Pol oscillator. These findings suggest that, when observations are limited, using an accurate numerical approximation of the state change over a finite interval as a physics constraint offers a useful alternative to the pointwise differential constraints of standard PINNs.

\section*{CRediT authorship contribution statement}
\noindent\textbf{Fumikazu Miwakeichi:} Conceptualization, Software, Investigation, Formal analysis, Visualization, Writing -- original draft, Writing -- review \& editing.

\noindent\textbf{Keisuke Yano:} Methodology, Visualization, Writing -- review \& editing.

\noindent\textbf{Akifumi Okuno:} Methodology, Writing -- review \& editing.

\section*{Declaration of competing interest}
The authors declare that they have no competing interests.

\section*{Acknowledgments}
This work was carried out under the auspices of the NIFS Collaboration Research Program (\mbox{NIFS25KISS041}) and was supported by JSPS KAKENHI Grant Numbers \mbox{JP21K17718}, \mbox{JP22H05106}, \mbox{JP24K15079}, \mbox{JP25K00986}, and \mbox{JP25K03087}, by the OML Project of the National Institutes of Natural Sciences (NINS program No. \mbox{OML012511}), and by JST, Japan, through the ARiSE Program (Grant Number \mbox{JPMJAR2635}) and CREST (Grant Number \mbox{JPMJCR26E6}).

\section*{Data and code availability}
The data and code supporting the findings of this study are available from the corresponding author upon reasonable request.

\section*{Declaration of generative AI and AI-assisted technologies in the manuscript preparation process}

We used ChatGPT, Codex, and Claude to help organize the literature, refine the manuscript's structure, and proofread the text. We reviewed the final manuscript and take full responsibility for its content.

\bibliographystyle{model1b-num-names-citation-order}
\bibliography{references,references_claude}
\end{document}